\documentclass[
reprint,
superscriptaddress,
showpacs,
preprintnumbers,
nofootinbib,
nobibnotes,
amsmath,
amssymb, 
aps,
prd,
onecolumn,
notitlepage,
longbibliography,
floatfix
]{revtex4-1}

\usepackage[utf8]{inputenc} 
\usepackage[normalem]{ulem}
\usepackage{graphicx}
\usepackage{dcolumn}
\usepackage[colorlinks=true,allcolors=purple]{hyperref}
\usepackage{url}
\usepackage{enumerate}

\usepackage{mathrsfs} 
\usepackage[dvipsnames,table]{xcolor}
\usepackage{cancel}
\usepackage{bbold}
\usepackage{braket}
\usepackage{physics}
\usepackage{multirow}
\usepackage[capitalize]{cleveref}
\usepackage{xspace}
\usepackage{comment}
\usepackage{tikz}
\usepackage[compat=1.1.0]{tikz-feynman}
\usepackage{fontawesome} 

\definecolor{palatinate}{rgb}{0.494, 0.192, 0.482}
\definecolor{blue-violet}{rgb}{0.33, 0.17, 0.89}
\def\ltap{\ \raise.3ex\hbox{$<$\kern-.75em\lower1ex\hbox{$\sim$}}\ }
\def\gtap{\ \raise.3ex\hbox{$>$\kern-.75em\lower1ex\hbox{$\sim$}}\ }
\def\lsim{\ \raise.3ex\hbox{$<$\kern-.75em\lower1ex\hbox{$\sim$}}\ }
\def\gsim{\ \raise.3ex\hbox{$>$\kern-.75em\lower1ex\hbox{$\sim$}}\ }

\newcommand{\be}{\begin{equation}}
\newcommand{\ee}{\end{equation}}
\newcommand{\beq}{\begin{equation}}
\newcommand{\eeq}{\end{equation}}
\newcommand{\bea}{\begin{eqnarray}}
\newcommand{\eea}{\end{eqnarray}}
\newcommand{\bear}{\begin{eqnarray}}
\newcommand{\eear}{\end{eqnarray}}

\begin{document}
\preprint{MI-HET-900, FERMILAB-PUB-26-0849-T}

\title{Improving searches for off-axis beam-produced dark matter at ICARUS}

\author{Lua F.T. Airoldi}
\email{lua.airoldi@usp.br}
\affiliation{Instituto de F{\'i}sica, Universidade de S{\~a}o Paulo, C.P. 66.318, 05315-970 S{\~a}o Paulo, Brazil}
\author{Kevin J. Kelly}
\email{kjkelly@tamu.edu}
\affiliation{Department of Physics and Astronomy, Mitchell Institute for Fundamental Physics and Astronomy, Texas A\&M University, College Station, TX 77843, USA}
\author{Pedro A.N. Machado}
\email{pmachado@fnal.gov}
\affiliation{Particle Theory Department, Fermi National Accelerator Laboratory, Batavia, IL 60510, USA}
\author{Kiet Nguyen}
\email{knguyen20@tamu.edu}
\affiliation{Department of Physics and Astronomy, Mitchell Institute for Fundamental Physics and Astronomy, Texas A\&M University, College Station, TX 77843, USA}
\author{Renata Zukanovich Funchal}
\email{zukanov@if.usp.br}
\affiliation{Instituto de F{\'i}sica, Universidade de S{\~a}o Paulo, C.P. 66.318, 05315-970 S{\~a}o Paulo, Brazil}

\date{\today}

\begin{abstract}
    We study the production and detection of light, sub-GeV dark matter in neutrino facilities, with a particular emphasis on the ICARUS detector situated in Fermilab's NuMI beamline.
    We highlight a number of improvements to previous analyses, in light of background neutrino/electron scattering events.
    Additionally, we consider alternative dark-sector models to previous considerations, including the standard dark-photon mediated scenario as well as an electrophilic gauge boson model.
    In both cases, we consider standard production mechanisms (light meson decay) as well as secondary production through electromagnetic showers (electron/positron bremsstrahlung as well as resonant annihilation producing the mediator particle).
    The different models yield different production distributions, enabling ICARUS to target different signal classes in order to optimize its sensitivity.
    Most notably, the fact that ICARUS sits off-axis in the NuMI beamline allows it to leverage precision angular reconstruction to better separate the signatures of dark matter scattering with electrons from those of neutrino/electron scattering backgrounds.
    Using a gradient-boosted decision tree (GBDT) to best separate signal from background, we find that with modest exposure, ICARUS has world-leading sensitivity to both the dark-photon- and electrophilic-mediated dark-matter scenarios, competitive with the NA64 experiment.
    Both the GBDT separation and the consideration of electromagnetic production are critical in ICARUS reaching such strong sensitivity.
\end{abstract}

\maketitle

\section{Introduction}\label{sec:Introduction}
Despite numerous cosmological and astrophysical observations 
over a wide range of distance scales of gravitational phenomena that provide  evidence for the existence of Dark Matter (DM), its fundamental particle nature remains one of the most stubborn enigmas in  particle physics. For decades, the dominant paradigm guiding both theoretical and experimental endeavors has been the Weakly Interacting Massive Particle (WIMP) hypothesis. This elegant framework posits a stable particle with a mass spanning the 10 GeV to 1 TeV scale, featuring an interaction cross-section characteristic of the electroweak interaction. Such a particle naturally yields the presently observed relic abundance through the thermal freeze-out mechanism, a remarkable convergence often dubbed the {\em WIMP Miracle}.

Unfortunately, this classic paradigm has been relentlessly constrained by a wealth of null results~\cite{Bertone:2004pz}. Terrestrial direct detection experiments have pushed upper limits to extraordinary depths, squeezing the remaining WIMP parameter space tightly against the looming ``neutrino fog''~\cite{LZ:2024zvo,PandaX:2024qfu, XENON:2026gxb}. Concurrently, high-energy runs at the Large Hadron Collider (LHC) have failed to uncover any missing-energy signatures indicative of electroweak-scale dark partners, while indirect detection probes have found no definitive traces of WIMP-WIMP annihilation in high-density regions of the Galactic Center~\cite{ATLAS:2024kpy, CMS:2024zqs, Fermi-LAT:2025gei, HESS:2022ygk}.
While the systematic exploration of the remaining WIMP parameter space must be rigorously pursued to its natural conclusion, the community has increasingly recognized the imperative of pivoting toward alternative frontiers~\cite{Feng:2010gw}. Among these, the hunt for feebly interacting, light dark sectors has emerged as a compelling frontier~\cite{Jaeckel:2010ni,Antel:2023hkf}. 
The light dark sector framework is particularly appealing because it strikes a powerful balance: it naturally explains DM as a thermal freeze-out relic while remaining eminently testable across a wide range of masses and couplings accessible to high-intensity accelerator experiments~\cite{deNiverville:2011it,Izaguirre:2015yja}.

Within the sub-GeV mass regime, one of the most theoretically interesting frameworks extends the Standard Model (SM) by introducing a secluded local gauge symmetry, U(1)$_D$,  
associated with a low-mass, spin-1 vector boson, $A'$.
Upon the spontaneous breaking of this dark symmetry, the mediator can acquire a mass $m_{A'} \lesssim 1 $ GeV. Nested within this dark sector, the DM candidate itself can be elegantly realized as a complex scalar field, $\chi$, which carries a non-zero charge under U(1)$_D$ and has a mass $m_\chi$. A key virtue of this framework is that the portal-mediated communication between the dark and SM sectors can be naturally established without the proliferation of new, ad-hoc fermions. Instead,  the connection can be achieved via two distinct portals: (i) kinetic mixing between the field strength tensors of the dark gauge boson and the SM hypercharge/electromagnetic field, wherein $A'$
manifests as a {\em dark photon}  mediator, or (ii) direct vector coupling to SM fermions through anomaly-free currents coupled to the lepton number. Since we are primarily interested here in scenarios where $L_e$, the electron flavor number, is involved, $A'$ serves as, and will be referred to as, an {\em electrophilic} mediator.

Both scenarios are already subject to important constraints from cosmology and from a variety of accelerator, collider, neutrino oscillation and scattering experiments. In the mass range of interest here, $m_{\chi} \lesssim$ few hundred MeV, the most relevant limits are the cosmological and the accelerator ones.

The annihilation of complex scalar dark matter into SM fermions is $p$-wave suppressed, which allows it to evade the Planck Cosmic Microwave Background (CMB) energy-injection bounds down to $m_\chi \sim$ few MeV. Nevertheless, the effective number of relativistic degrees of freedom, $N_{\rm eff}$, inferred from CMB anisotropies and combined with the primordial abundances from Big Bang Nucleosynthesis, strongly constrains the mass of thermally produced dark matter. This yields a lower bound $m_{\chi} \gtrsim 4$~MeV~\cite{Giovanetti:2021izc, Sabti:2019mhn}, which appears to be robust against both the dark matter spin and the mass ratio $m_{A'}/m_\chi$.

The strongest accelerator limit comes from the NA64-$e^\pm$ experiment at CERN, which searches for dark photons produced in two ways: (i) dark bremsstrahlung, $e^\pm Z \to e^\pm Z A'$, where electrons (positrons) scatter off a nucleus of charge $Z$; and (ii) resonant annihilation, $e^+ e^- \to A'$. The $A'$ then decays promptly and invisibly, $A' \to \chi \bar\chi$, leaving missing energy as the signature. This experiment sets stringent limits for $m_{A'} \lesssim 1$~GeV, in particular, in the $200 \lesssim m_{A'}/{\rm MeV} \lesssim 350$~\cite{NA64:2025ddk} range. We will see ICARUS can be competitive with this experiment for $m_{A'} \lesssim 60$ MeV. 

Our paper is organized as follows. In Section~\ref{sec:Models} we define the light DM models and their parameters. In Section~\ref{sec:ProductionDetection} we  discuss the signal 
production  mechanisms we consider, as well as the detection by DM-electron elastic scattering in the ICARUS detector, comparing signal and expected neutrino-background distributions across observables and model assumptions. In Section~\ref{sec:BackgroundReduction}, we present our machine-learning background-reduction strategy based on a gradient-boosted decision tree (GBDT) and compare our projected constraints with existing limits. Finally, we summarize our conclusions in Section~\ref{sec:Conclusions}.

\section{Models of Interest}\label{sec:Models}
We are interested in scenarios in which dark matter is light (below a few hundred MeV) and interacts with the Standard Model via a new, light mediator particle.
Such scenarios have been studied extensively. We direct the interested reader to Ref.~\cite{Gori:2022vri} for a summary of recent theoretical considerations and experimental results searching for such particles in terrestrial experiments.

For definiteness, we consider complex scalar dark matter. The choice between scalar and fermionic dark matter has only a marginal impact on the experimental sensitivity of a detector such as ICARUS, but it plays a more significant role in the cosmological interpretation, such as when mapping parameter space onto thermal freeze-out relic-density targets.
Additionally, we will consider two different classes of mediators, specifically a dark photon and an anomaly-free gauge boson with a direct coupling to electrons. While different conventions exist in the literature, we will refer to such mediators as $A^\prime$ and rely on labeling to indicate which type of mediator is being studied in a given analysis/result.

With that in mind, our two models of interest are
\begin{itemize}
\item \textbf{Dark-Photon-mediated DM} (DPDM): In this scenario, the light mediator particle $A^\prime$ is a dark photon with mass $m_{A^\prime}$, which interacts with the SM via kinetic mixing (strength $\varepsilon$) with the SM photon. We will consider the DM to be a scalar particle $\chi$ so that the interaction Lagrangian for the dark sector is
\begin{align}
    \mathcal{L}_{\rm DPDM} \supset A^\prime_\mu (g_D J^\mu_{D}+ \varepsilon e J^\mu_{\rm em})  \, , 
\end{align}
where  $J^\mu_{D}= i (\chi^* \partial^\mu \chi - \chi \partial^\mu \chi^*)$  is the DM current, 
$g_D \equiv \sqrt{4 \pi \alpha_D}$ is the dark gauge coupling,
and $J^\mu_{\rm em}= \sum_f q_f \bar f \gamma^\mu f$ is the electromagnetic current for SM fermions $f$ with charge $q_f$  \cite{Holdom:1985ag}. 

\item \textbf{ElectroPhilic-gauge-boson mediated DM} (EPDM): Here, we alternatively consider a gauge boson of $U(1)_{L_e - L_\ell}$, where $\ell=\mu$ or $\tau$. Generally, such scenarios will generate loop-induced kinetic mixing with the photon, leading to a (suppressed) coupling with other SM-charged particles. Similarly, we will consider a scalar DM particle, with the interaction Lagrangian
\begin{align}
    \mathcal{L}_{\rm EPDM} \supset A^\prime_\mu (g_D J^\mu_{D}+ g_{e\ell} J^\mu_{\rm e \ell}) \, , 
\end{align}
where $g_{e\ell}$ is the coupling between the new gauge boson and the current $J^\mu_{\rm e\ell}= \bar{e} \gamma^\mu e + \bar\nu_e \gamma^\mu P_L \nu_e - \bar \ell \gamma^\mu \ell - \bar \nu_\ell \gamma^\mu P_L \nu_\ell$. The dark current $J_D^\mu$ is the same here as in the DPDM scenario.
\end{itemize}

In both cases, we will assume that the mass of the DM, $m_\chi$, is less than half that of the mediator, $m_{A^\prime}$, so that the mediator may decay on-shell into DM particle pairs. As is often the case in the literature, we will illustrate this case by taking $m_\chi =m_{A'}/3$.
Accelerator facilities such as the setup with ICARUS at NuMI may probe other regimes of this mass relationship, and we leave such explorations to future work.
Additionally, we will assume that $g_D\gg \varepsilon e, g_{e\ell}$ such that the branching ratio $A'\to\chi  \chi^*$ dominates.
There are three free parameters for either model: $\alpha_D$, $m_\chi$ and $\kappa$, where $\kappa \equiv e \varepsilon \;  (g_{e\ell})$  for DPDM (EPDM).

In both models, we will work with the parameter $y$ which governs the relic abundance of DM present in the universe today, assuming a thermal freeze-out~\cite{Caputo:2026pdw}. In both cases, we can express this as $y \equiv (\kappa/e)^2 \alpha_D (m_\chi/m_{A^\prime})^4$ -- in~\cref{sec:BackgroundReduction} we will explore the sensitivity to $y$ from ICARUS relative to the target predicted if $\chi$ comprises the full relic abundance of DM in the universe today.

\section{Signal \& Background -- Production \& Detection}\label{sec:ProductionDetection}
In neutrino facilities, such classes of light DM are produced via a number of mechanisms. Through the remainder of this work, we will focus on  light DM signatures in neutrino facilities in which the dark matter particles scatter elastically off electrons inside the detector. In this section, we detail the manner in which DM can be produced in these environments, as well as the tools we use for simulating such production. We compare this production and the resulting light DM flux against that of neutrinos through the ICARUS detector from the NuMI beam.
Afterwards, we turn to detection, reviewing the scattering cross sections and kinematics of both  light DM and neutrinos scattering with electrons.

\subsection{Production}\label{subsec:Production}
Here, we focus on the scenario in which the mediator (DPDM, EPDM) is heavier than twice the light DM mass; then we can divide our study into the various production mechanisms of the mediator (which will subsequently decay into DM pairs preferentially over SM final states).

Generally, we will divide our classification into ``primary'' production and ``secondary'' production:
\begin{itemize}
    \item \textbf{Primary production:} This category includes either the direct production of the mediator through proton bremsstrahlung, or via light, pseudoscalar meson decays. Proton bremsstrahlung is commonly described using the Fermi--Williams--Weizs\"acker (equivalent photon) method \cite{Fermi:1924tc,Williams:1934ad,vonWeizsacker:1934nji}, which was applied to dark vector production in beam-dump data in Ref.~\cite{Blumlein:2013cua} and to light DM production and scattering in neutrino beams in Ref.~\cite{deNiverville:2016rqh}. The meson-decay category includes $\pi^0$ and $\eta$ decays, which we focus on for this study as they dominate production for much of the relevant parameter space at ICARUS. Production via proton bremsstrahlung will be addressed in future work.

    We simulate this production by generating SM mesons, $\pi^0$ and $\eta$, using \textsc{Pythia8} \cite{Bierlich:2022pfr} for $120$~GeV protons on target to mimic the NuMI beam. Since we include only mesons from the primary proton interaction, our meson-decay rates should be regarded as conservative, as secondary interactions in the target enhance the off-axis flux appreciably per Refs. ~\cite{Breitbach:2021gvv,Celentano:2020vtu}. Assuming that the mediator mass is less than the neutral meson mass, but heavier than twice the dark matter mass, we simulate the chain of on-shell decays $\mathfrak{m} \to \gamma A^\prime$, $A^\prime \to \chi \chi^*$.
    \item \textbf{Secondary production:} This category leverages the electromagnetic shower that forms as energy is deposited in the proton-beam target (or the downstream absorber \cite{Kelly:2021xbv}). The shower can produce mediators via a number of processes, dominated by resonant production ($e^+ e^-$ annihilation) and electron/positron bremsstrahlung \cite{Marsicano:2018krp,Nardi:2018cxi,Celentano:2020vtu}.

    These mechanisms are simulated using \texttt{PETITE}~\cite{Blinov:2024pza}, using the same $\pi^0$ generated above from \textsc{Pythia8} to seed the electromagnetic shower. Then, \texttt{PETITE} simulates the production of on-shell $A^\prime$ mediators from electron/positron bremsstrahlung $e^\pm Z \to e^\pm Z A^\prime$, dark-Compton scattering $\gamma e^- \to e^- A^\prime$, or dark-annihilation $e^+ e^- \to (\gamma) A^\prime$. The $A^\prime$ then decays promptly into $\chi\chi^*$ pairs.
\end{itemize}

The different production mechanisms will have varying relevance depending on the masses of DM/mediator particles, as well as which specific model we are considering. 
This is especially true because we are interested in the off-axis production; ICARUS is situated approximately $100$~mrad off-axis with respect to the NuMI beam direction.
Different DM production mechanisms have significantly varying angular dependence \cite{Coloma:2015pih,DeRomeri:2019kic,Breitbach:2021gvv}, and this can vary with the DM/mediator masses as well. The off-axis location of ICARUS in the NuMI beam has also been exploited in studies of Higgs-portal scalars~\cite{Batell:2019nwo}, heavy neutral leptons from the NuMI absorber~\cite{Kelly:2021xbv}, and scalar-portal dark matter detected through single photons~\cite{Dutta:2025sba}.

As a concrete example, let's consider two benchmark points within the DPDM model:
\begin{enumerate}
    \item $m_\chi = 10$~MeV $= m_{A^\prime}/3$, $\varepsilon = 4 \times 10^{-5}$,
    \item $m_\chi = 70$~MeV $= m_{A^\prime}/3$, $\varepsilon = 4 \times 10^{-5}$.
\end{enumerate}
These quantities are sufficient to specify the DM production rate, as the meson branching fractions into $A^\prime$ are proportional to $\varepsilon^2$ and the production rate via electromagnetic processes scales like $\varepsilon^2 e^2$.

\begin{figure}[!t]
    \centering
    \includegraphics[width=0.95\linewidth]{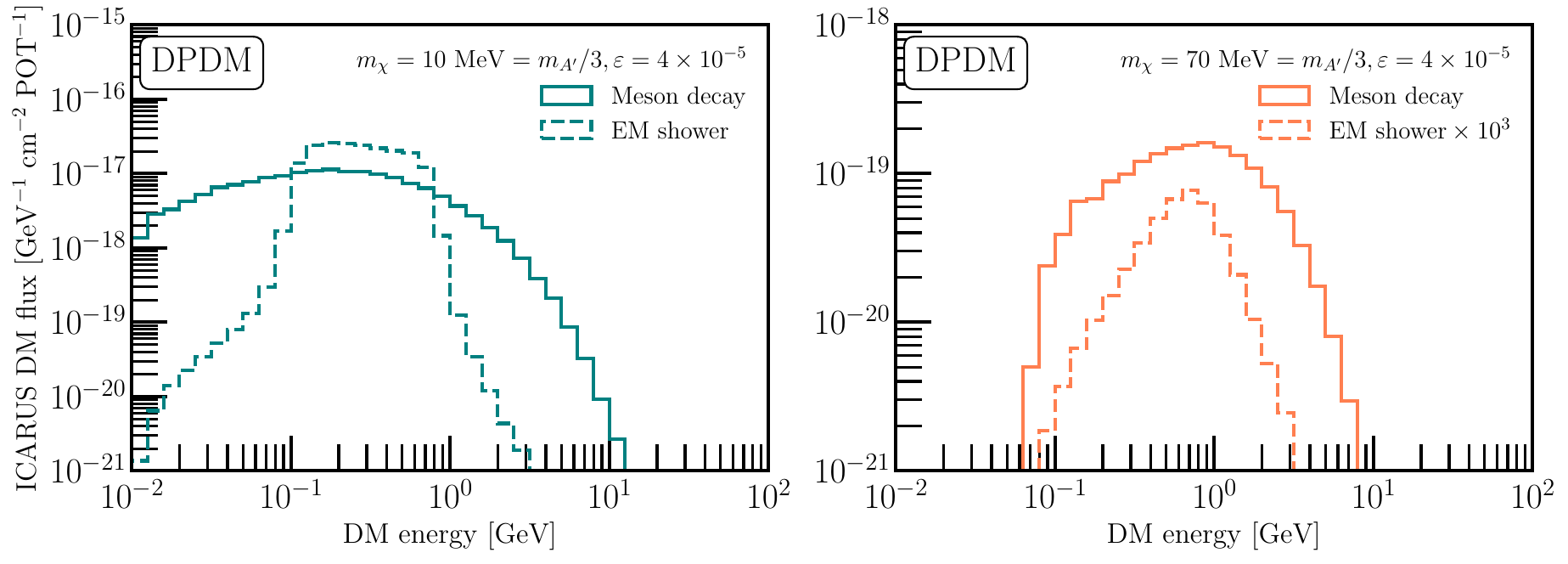}
    \caption{Dark matter flux at ICARUS produced by the NuMI beam for two benchmark scenarios of the DPDM model, $m_\chi = 10$~MeV $= m_{A^\prime}/3$ (left) and $m_\chi = 70$~MeV = $m_{A^\prime}/3$ (right), both assuming $\varepsilon = 4 \times 10^{-5}$. In both panels, we show the flux coming from meson decay (dominated by $\pi^0$ decay in the left panel and $\eta$ decay in the right, solid), as well as from the electromagnetic shower (dashed; shower production is dominated by positron annihilation in the left panel and by electron/positron bremsstrahlung in the right).}
    \label{fig:DetectorFlux_two_benchmarks}
\end{figure}

We can use the methods above to simulate the production of such DM states in the NuMI beamline. 
For these benchmarks, we simulate the flux passing through ICARUS by only accepting the DM particles whose trajectory intersects with the detector -- the fluxes for the two benchmark points are shown in~\cref{fig:DetectorFlux_two_benchmarks}.
We have compared these fluxes with the total \textit{diffuse} flux of DM produced by the NuMI beam out to off-axis positions encompassing ICARUS and find that the resulting DM flux is not very different.

For the heavier benchmark mass, production is overwhelmingly dominated by the meson decays -- note that the dashed shower-produced DM sample is rescaled by a factor of $10^3$ so that it can be more easily compared against the meson-produced sample.
At the lighter mass, however, there is substantial DM production from electromagnetic processes.
The dominant electromagnetic process leading to this flux is positron annihilation on atomic electrons in the NuMI target -- this has a resonant energy of approximately $m_{A^\prime}^2/2m_e \approx 900$~MeV. The $A^\prime$ decays to pairs of $\chi$, which share the energy, leading to this broad distribution of $\chi$ reaching the detector spanning approximately $100$~MeV to $1$~GeV.

\begin{table}[!b]
    \centering
    \caption{Summary of the dependence on new-physics model parameters for DM production through either primary neutral meson decay or through secondary production via electromagnetic showers. We also include the rescaling factor needed to translate the simulated dark matter flux from the DPDM $\varepsilon =1$ to the EPDM scenario with $g_{e\mu}=1$.
    \vspace{0.5em}}
    \begin{tabular}{c||c|c}
    \textbf{DM Production Parameter Dependence} & Meson Decay & Electromagnetic Secondaries \\ \hline\hline
    DPDM Scenario & $\varepsilon^2$ & $\varepsilon^2 e^2$ \\ \hline
    EPDM Scenario & $\varepsilon_{e\ell}(m_{A^\prime})^2$ & $g_{e\ell}^2$ \\ \hline\hline
    Rescaling from $\varepsilon = 1$ $\to$ $g_{e\mu} = 1$ & $\varepsilon_{e\mu}(m_{A^\prime}\sim 100 \, {\rm MeV})^2 \approx 10^{-3}$ & $1/e^2 \approx 10$
    \end{tabular}
    \label{tab:ProductionRescaling}
\end{table}
In~\cref{fig:DetectorFlux_two_benchmarks}, we assumed that we have a mediator that couples to the SM via a dark-photon current; if instead we assumed an electrophilic gauge boson ($L_e - L_\mu$ or $L_e - L_\tau$), the relative importance of these different contributions would change.
Instead of $\varepsilon$ (the dark photon's kinetic mixing) being a free parameter, we now have $g_{e\ell}$, the new gauge coupling.
In this case, the loop induced kinetic-mixing coupling $\varepsilon_{e \ell} (m_{A'}^2) = g_{e \ell} f(m_e^2,m_\ell^2,m_{A'}^2)$, which is proportional to $g_{e \ell}$ and depends on $m_{A'}$, 
will drive the primary production. See Refs. \cite{Bauer:2018onh} and \cite{Berryman:2019dme} for further discussions on this factor.
For $L_e - L_\mu$, this leads to $\varepsilon_{e\mu}(m_{A'})^2 \sim 10^{-3.5}\, g_{e\mu}^2$ ($10^{-4}\, g_{e\mu}^2$) for $m_{A'} = 10$ ($100$)~MeV, i.e., an overall reduction of meson-decay-produced DM by a factor $\sim 10^{-3.5}$--$10^{-4}$, depending on $m_{A'}$, and an enhancement of a factor of $1/e^2 \sim 10$ considering $\varepsilon = g_{e\mu}$ for the shower-produced sample (a similar dominance of electromagnetic production for gauge bosons coupled directly to electrons was found for visibly decaying $L_e - L_\mu$ and $L_e - L_\tau$ bosons at the DUNE near detector and in MiniBooNE’s beam-dump data~\cite{Capozzi:2021nmp}, and for long-lived dark photons and $L_e - L_{\mu,\tau}$ bosons at SHiP, where electromagnetic cascades increase the event rate by three to four orders of magnitude relative to primary production~\cite{Zhou:2024aeu}).
While we don't include proton bremsstrahlung as an additional ``primary'' dark matter source, its production rate would also suffer from this loop-induced kinetic mixing factor when shifting from the DPDM scenario to the EPDM one.

The DM fluxes, for reasonable model-parameter values, are naturally dwarfed by the neutrino flux at the detector from NuMI -- this can, however, be compensated by the higher DM/electron scattering cross sections compared with neutrino/electron ones. 
\begin{figure}[!t]
\centering
\includegraphics[width=0.475\linewidth]{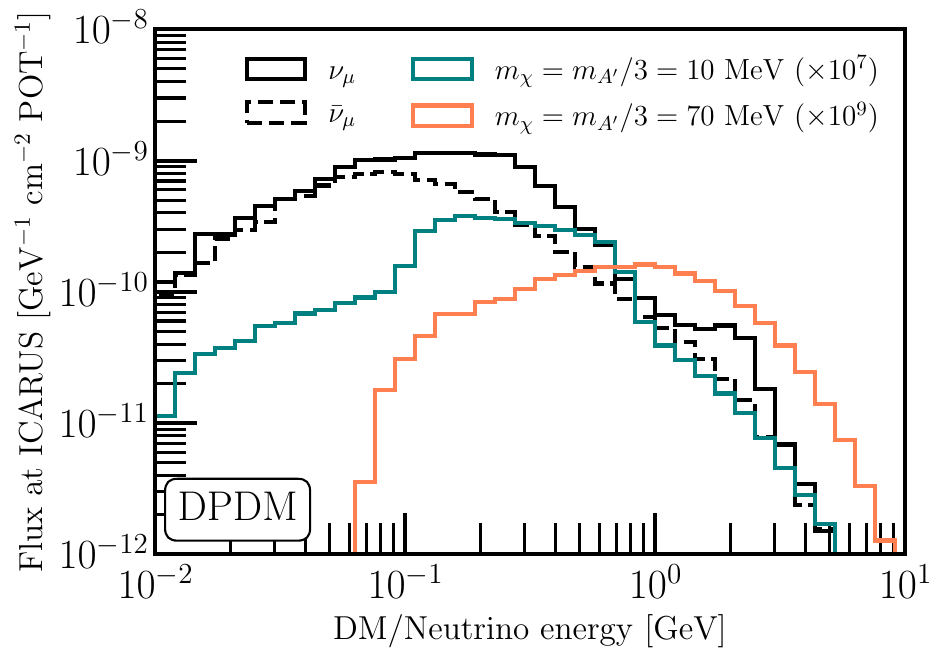}
\caption{Comparison between the DPDM scenario (teal and orange, including rescaling factors) and neutrino (black) fluxes at ICARUS from the NuMI beam operating in neutrino mode. For the dark matter, we show the same two benchmark scenarios considered in~\cref{fig:DetectorFlux_two_benchmarks} with $\varepsilon = 4 \times 10^{-5}$.
\label{fig:DM_nu_flux_comparison}}
\end{figure}
Neutrino fluxes are simulated using charged- and neutral-meson distributions -- $\pi^\pm$, $K^\pm$, and $K_L^0$ -- generated using \texttt{g4numi} \cite{g4numi, Aliaga:NuMIflux, Agostinelli:Geant4, Allison:Geant4a, Allison:Geant4b}, decayed via Monte Carlo, and propagated to the ICARUS detector location. This also includes neutrinos produced via meson/muon decay-at-rest; these provide a substantial contribution to the neutrino flux at very low energies but are not significant in the electron-recoil analysis to follow. In general, all fluxes and neutrino-background simulations are assuming data collected in forward-horn-current, {\it i.e.,} the neutrino mode. However, due to the off-axis position of ICARUS relative to the NuMI beam, a significant antineutrino flux contributes to our expected background.

We show a comparison of the neutrino flux (the $\nu_\mu$ and $\bar\nu_\mu$ decay-in-flight-produced flux components, which dominate\footnote{Additional contributions, including those from decay-at-rest, are included in our background simulations that follow. Further neutrino-flux details are provided in Appendix~\ref{app:neutrino_fluxes}.}) vs.~the two DM cases in~\cref{fig:DM_nu_flux_comparison}. Here, we have rescaled our DM flux by $10^7$ or $10^9$ so that the spectral comparison between it and the neutrino fluxes is possible. Overall, we find that the spectral shape of the lighter, $10$~MeV DM flux is similar to that of the neutrinos, falling off steeply for energies above ${\sim} 500$~MeV. For heavier DM masses, this spectrum is pushed to higher energies, driven typically by the heavier $A^\prime$ mediator mass. Given these observations, we expect that the most significant differences between DM- and neutrino-electron scattering will arise in the scattering cross sections. For completeness, further neutrino flux distributions, broken down by neutrino flavor and production mechanism, are provided in Appendix~\ref{app:neutrino_fluxes}.

\subsection{Electron-scattering Detection}\label{subsec:Detection}
Our signal consists of elastic dark-matter/electron scattering off the plentiful electron targets within the ICARUS detector -- this will lead to signals of high-energy, very forward electrons with no corresponding hadronic activity. Here, we will detail the specifics of this signal (its cross section, kinematical observables, etc.), before turning to the (sizable) neutrino/electron scattering backgrounds that make such searches challenging.

Light dark matter that interacts with the SM via a light vector mediator will scatter elastically off electrons inside of the ICARUS detector -- this process has been explored thoroughly for various other fixed-target experiments in Refs.~\cite{deNiverville:2011it,deNiverville:2012ij,deNiverville:2016rqh,DeRomeri:2019kic,Breitbach:2021gvv,MiniBooNEDM:2018cxm,Izaguirre:2015yja, Batell:2009di, Izaguirre:2013uxa, Kahn:2014sra, Coloma:2015pih, deNiverville:2018dbu, DeRomeri:2019kic, Buonocore:2019esg}. For light dark matter interacting with energy $E_{\chi}$, the center-of-mass energy squared is $s = m_{\chi}^2 + m_e^2 + 2 m_e E_{\chi}$; the differential cross section of this scattering with respect to the electron's recoil kinetic energy $E_R = E_{e} - m_e$ is\footnote{For concreteness here, we work assuming $\chi$ is a scalar DM particle; results for fermionic DM are very similar from the perspective of relativistic DM/electron scattering. Additionally, we also assume that, for EPDM, the coupling to electrons via $g_{e\ell}$ dominates over that from loop-induced kinetic mixing -- $e \varepsilon \ll g_{e\ell}$.}
\begin{align}\label{eq:sigmaDM}
    \frac{d\sigma_{\chi}}{d E_R} &= \frac{ \kappa^2 \alpha_D}{(E_{\chi}^2 - m_{\chi}^2) (2 m_e E_R + m_{A^\prime}^2)^2} \times \left(2 m_e E_{\chi}^2 - s E_R + m_e^2 E_R\right).
\end{align}
Here, $\kappa = e\varepsilon (g_{e\ell})$ in the DPDM (EPDM) model.
In the limit of relatively large recoil energies, these two models are practically indistinguishable. The denominator structure, $\propto (2 m_e E_{R} + m_{A^\prime}^2)^2$, leads to preferentially small electron recoil energies, especially when considering light mediators.

For comparison, neutrino-electron scattering for neutrino energy $E_\nu$, via $Z$-boson (and $W$-boson, for electron neutrinos) can be expressed as
\begin{align}\label{eq:sigmaNu}
    \frac{d\sigma_{e\nu \text{ES}}}{dE_R} &= \frac{2 G_F^2 m_e}{\pi} \left( g_1^2 + g_2^2\left( 1 - \frac{E_R}{E_\nu}\right)^2 - g_1 g_2 \frac{m_e E_R}{E_\nu^2}\right),
\end{align}
where the flavor-dependent constants are $g_1(\nu_e)=g_2(\bar \nu_e)=\frac{1}{2}+ \sin^2\theta_W, g_1(\nu_{\mu,\tau})=g_2(\bar \nu_{\mu,\tau})=-\frac{1}{2}+ \sin^2\theta_W$, $g_2(\nu_e)=g_1(\bar \nu_e)=g_1(\bar \nu_{\mu,\tau}) = g_2( \nu_{\mu,\tau})= \sin^2 \theta_W$, functions of the weak mixing angle $\sin^2\theta_W$. In contrast to the DM/electron scattering, neutrino/electron scattering has much milder $E_R$-dependence.

In both cases, there is a direct relationship between the outgoing electron's direction and its recoil energy. For DM/electron scattering, this can be expressed as
\begin{align}\label{eq:costheta}
    \cos\theta_e &= \frac{E_R (E_{\chi} + m_e)}{\sqrt{E_R (E_R + 2 m_e)} \sqrt{E_{\chi}^2 - m_{\chi}^2}},
\end{align}
where $\theta_e = 0$ corresponds to an outgoing electron in the same direction as the incoming DM particle. For neutrino/electron scattering, the corresponding direction can be obtained by taking $E_{\chi} \to E_\nu$ and $m_{\chi } \to 0$. Generically, this leads to very small angles \textit{with respect to the incoming particle's direction} and the well-known $E_R \theta_e^2 < 2 m_e$ relation. Here however, we note that the incoming particles' directions will be different for neutrino/electron scattering vs.~DM/electron scattering, a feature we will exploit in the next section.
Further details of how we simulate the neutrino/DM fluxes and their interactions with electrons are provided in Appendix~\ref{app:raybox}.

In~\cref{fig:dNdE_recoil}, we show the expected distribution of electron-recoil events from elastic neutrino-electron scattering as a function of the outgoing electron's kinetic energy, broken down by the various contributing neutrino fluxes.
\begin{figure}[!htbp]
    \centering
    \includegraphics[width=0.6\linewidth]{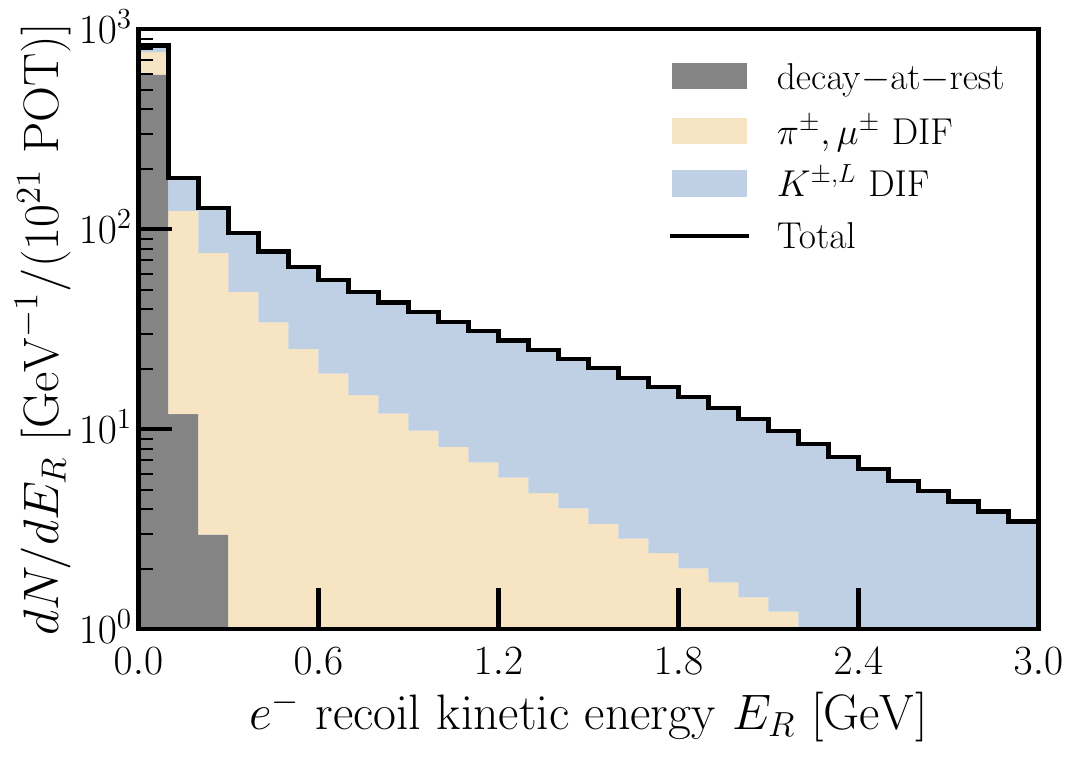}
    \caption{Expected distribution of pre-cut, truth-level neutrino/electron scattering backgrounds in ICARUS from the NuMI beam, scaled to a $10^{21}$~POT exposure. Different colors correspond to different neutrino sources; gray for various decay-at-rest contributions, dominating the low-energy portion of the spectrum, beige from charged-pion and muon decay in flight (DIF), and light blue from charged-kaon and $K_L^0$ decay in flight.\label{fig:dNdE_recoil}}
\end{figure}
We have not imposed any cuts or detector resolution on the electron recoil at this stage, and here we see that the dominant contribution comes from neutrinos produced via decay-at-rest; however, these events all pile up for $E_R \lesssim 100$~MeV and will likely be lost when we perform a more realistic analysis in the section to follow.
Overall, we find that, with $10^{21}$ protons on target (POT) of NuMI-beam exposure collected by ICARUS, we expect approximately 187 neutrino-electron scattering events. If we impose a minimum recoil energy cut of $100$~MeV, this drops to approximately 104 events.

\begin{figure}[!tbp]
    \centering
    \includegraphics[width=\linewidth]{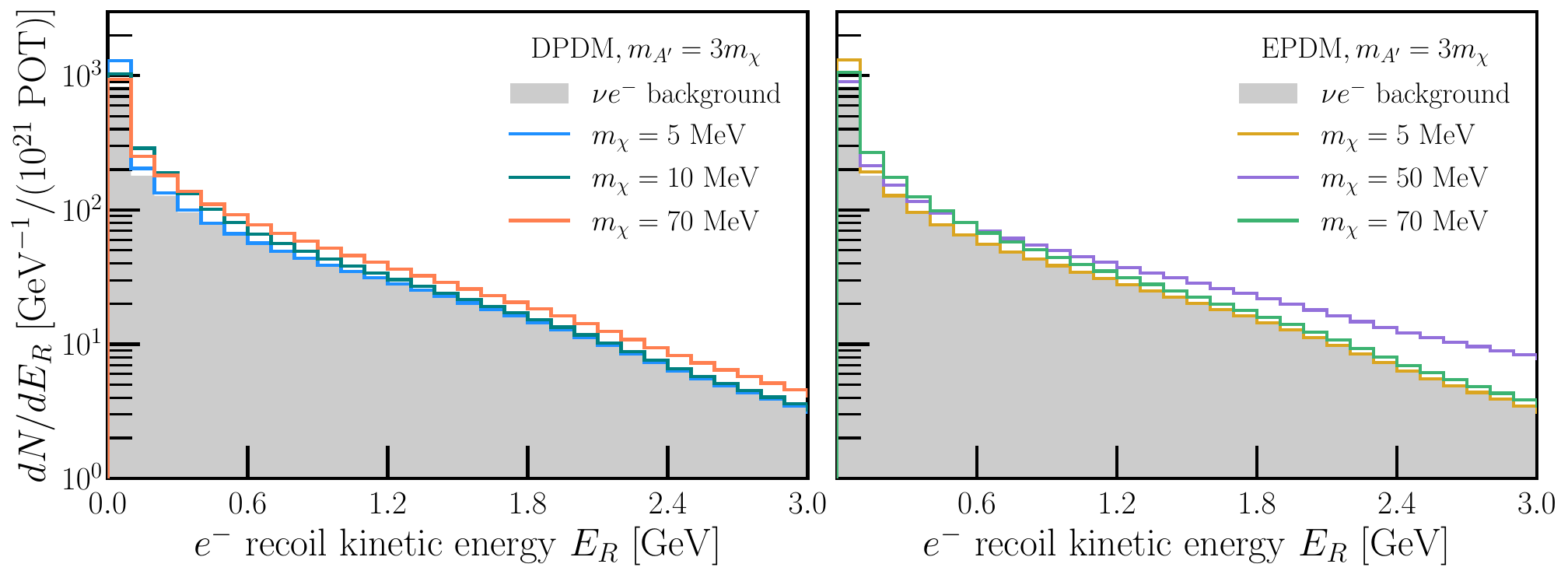}
    \caption{Truth-level recoil-energy distributions for single-electron scattering events: gray shows the neutrino/electron-scattering background shown in more detail in~\cref{fig:dNdE_recoil}, and colored lines show dark-matter/electron-scattering signals stacked on top -- all signal cases correspond to a rate of $50$~events, for clarity. The left (right) panel shows the DPDM (EPDM) case. 
    Different colors indicate different DM/mediator mass pairs -- in the DPDM scenario, we show $5/15$ MeV (blue), $10/30$~MeV (dark green), and $70/210$~MeV (orange); and in the EPDM, $5/15$~MeV (gold), $50/150$~MeV (purple), and $70/210$~MeV (green) -- all cases fixing the mass ratio to $m_\chi = m_{A^\prime}/3$.\label{fig:dNdE_signalbackground}}
\end{figure}

Extending this to compare against a dark-matter signal,~\cref{fig:dNdE_signalbackground} shows stacked histograms of signal-plus-background under a variety of model scenarios.
In both panels, the shaded gray histogram corresponds to neutrino-electron scattering backgrounds, the total coming from~\cref{fig:dNdE_recoil}.
The left panel shows potential signal distributions stacked on top of this under the DPDM model, and the right panel shows the EPDM scenario.
In all cases, signal distributions are rescaled so that the total signal rate is $50$~events -- while this is a dramatic amount, it is merely chosen so that the distributions and their shapes can be more easily seen.
The different colors correspond to three different mediator/DM masses -- we use different colors to distinguish between the DPDM/EPDM cases as indicated in the legend.

There are markedly different shapes among the different mediator masses, and from one panel to another for the same mass, in~\cref{fig:dNdE_signalbackground}, for several reasons.
First, as $m_{A'}$ increases, the differential cross section in~\eqref{eq:sigmaDM} shifts toward higher-energy electron recoils.
This trend is true across the different models, as we move from $5$~MeV up to $70$~MeV.
However, we also see a different trend in the right, electrophilic gauge boson panel -- the heavier-mass scenario prefers significantly higher energies.
This is because, in the electrophilic gauge boson scenario, at these masses, electromagnetic production, specifically from resonant $e^+ e^- \to A^\prime$ processes, dominates the DM production.
For a $210$~MeV mediator mass, such processes are resonant for ${\sim}40$~GeV mediator energies, and so the dark matter that reaches the detector is highly boosted. We will see in the coming section how these features lead to strong signal-vs.-background separation in an ICARUS analysis searching for dark matter.

We take these truth-level distributions and generate scattered electrons throughout the detector, according to the paths through the detector traversed by the neutrinos/DM.
For a given electron, we smear its energy assuming $\sigma_E = 6\% \times E$ and its direction assuming a $27$~mrad angular reconstruction \cite{NOvA:2025ykl}.
We also take a threshold of $E_R^{\rm reco.} \geq 75$~MeV to account for detector thresholds per Ref.~\cite{Buonocore:2019esg}.
\begin{figure}
    \centering
    \includegraphics[width=\linewidth]{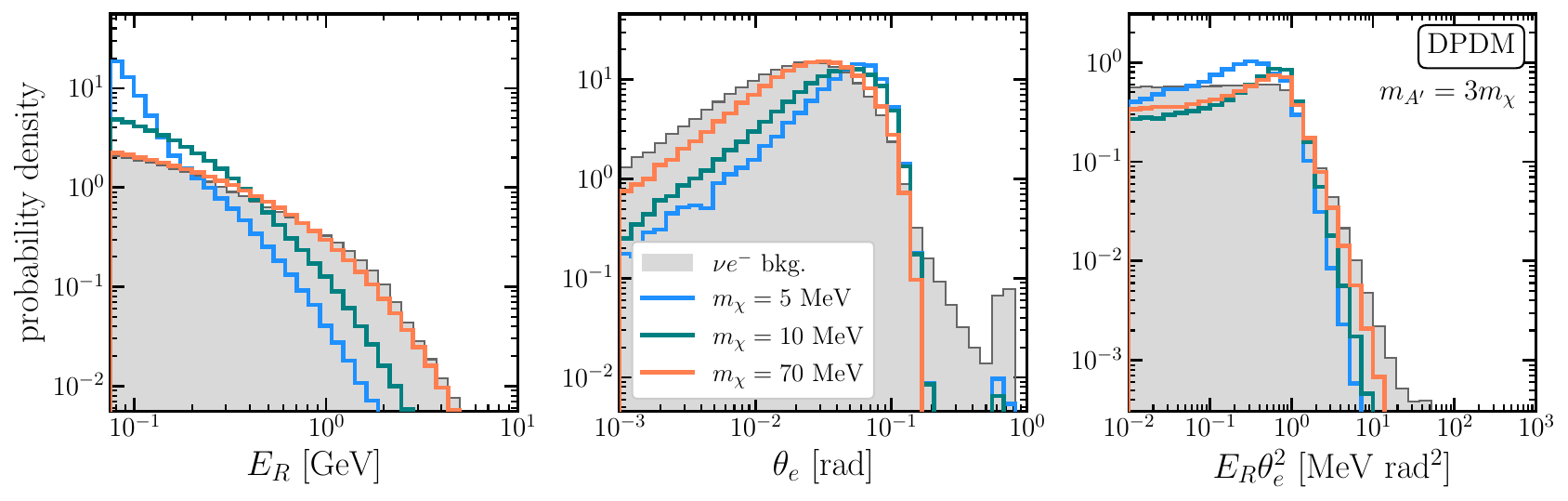}
    \caption{Probability distributions of reconstructed electrons from  background (gray shaded histogram) and DPDM signal (colored lines).\label{fig:ReconstructedFeatures}}
\end{figure}
From these reconstructed electrons, we can calculate several derived quantities.
First, we calculate $\theta_e$, the direction of the outgoing electron relative to the line-of-sight direction connecting the vertex of the event to the target location.
In general, we expect small $\theta_e$; however, events coming from neutrinos/DM produced in the NuMI absorber will pile up towards significantly higher $\theta_e$.
Second, we can calculate $E_R \theta_e^2$.
For a perfect detector, elastic scattering of either neutrinos or DM off electrons necessitates $E_R \theta_e^2 \leq 2 m_e \approx 1$~MeV.

These reconstructed quantities are shown for the expected background, as well as for three different DPDM signal scenarios, in~\cref{fig:ReconstructedFeatures}. Here we show probability distributions for easier discrimination among the various shapes.
We see that the low-mass dark matter scenario (blue) favors low-energy scattering, whereas the heavier masses give distributions that look very similar to the neutrino-electron scattering background, as expected.
The signal distributions all favor small $\theta_e$, although the background has a peak at larger $\theta_e$ coming from neutrinos produced in the NuMI absorber (for this model scenario and these mediator masses, signal production in the absorber is negligible).
Finally, we note that all distributions (signal and background) experience a sharp cutoff in $E_R \theta_e^2$ around $2 m_e$ -- the edge bleeding over comes from the aforementioned reconstruction effects.
The slight differences among the signal-vs.-background distributions in these and other derivable features motivate us to explore further signal/background separation using machine-learning techniques.
Going forward, we will assume that neutrino/electron scattering events are our only background and that other backgrounds (e.g.~from $\nu_e$ charged-current scattering) can be sufficiently reduced using the small-$E_R\theta_e^2$ requirement.

\section{Background Reduction via Machine Learning}\label{sec:BackgroundReduction}
As detailed in~\cref{subsec:Detection} and evident in~\cref{fig:ReconstructedFeatures}, there are substantial differences between the dark matter/electron scattering signal and the neutrino/electron scattering background, even after reconstruction effects are taken into account.
Previous works that have considered neutrino/electron scattering as a background treated this as irreducible and either accounted for it in a sensitivity analysis or attempted to look for deviations in the $E_R$ recoil-energy spectrum.
Here, we explore the capability of reducing backgrounds further using machine-learning based approaches.
We find that, for the case of the ICARUS search using the NuMI beamline, the $\mathcal{O}(100)$-background-event search can be, for some dark-matter masses, reduced to effectively a background-free search using this procedure.
For other masses, the kinematic similarity of the signal and background hinders us from performing any meaningful background reduction.

Our goal is as follows: for a given set of model parameters (including which type of mediator we are assuming: a dark photon or an electrophilic gauge boson), to train a gradient-boosted decision tree (GBDT) to separate the various background contributions from our signal.
To avoid the contributions of systematic uncertainties from hadronic interaction leading to differences in the expected neutrino energy distribution, we will study the model sensitivity from a cut-and-count approach.
For each trained GBDT, we will determine the optimal cut (on the GBDT score) to maximize this cut-and-count sensitivity, a trade-off between background rejection and signal efficiency.

We use \texttt{XGBoost}~\cite{Chen:2016btl} for this purpose, and provide the GBDT with equal numbers of training events for both the neutrino-scattering background and the dark-matter-scattering signals (deweighting the events we generated using the techniques described above by the accept/reject method prior to training).
The GBDT is provided with six reconstructed quantities for each event: the three-momentum of the electron and its vertex within the detector.
From these quantities, the network is free to reconstruct features which separate signal from background, including the features shown in~\cref{fig:ReconstructedFeatures}.\!\footnote{We have verified that the GBDT performance does not change significantly if we include these derived features explicitly in the training data, and so we keep the simple approach of electron momenta and vertices.}
\begin{figure}[!tbp]
\centering
\includegraphics[width=\linewidth]{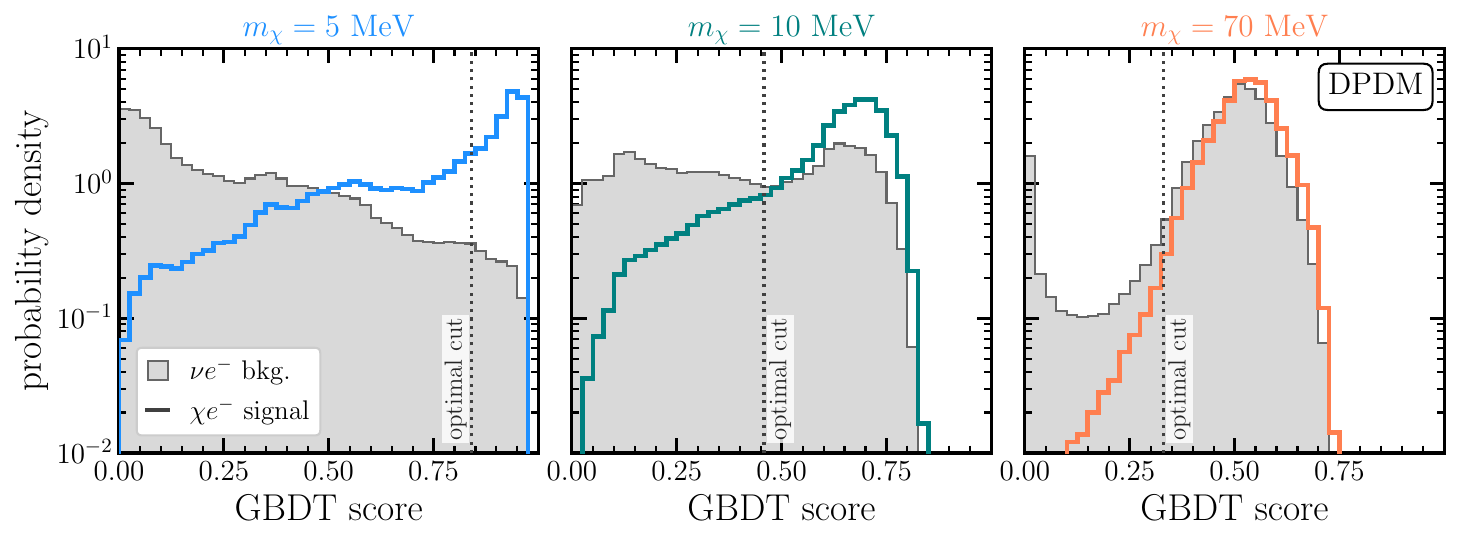}
\caption{GBDT scores for signal (colored lines) and neutrino-scattering background (gray shaded histograms) for dark-photon coupled dark matter and different DM masses for each panel. In each case, background (signal) GBDT scores are closer to $0$ ($1$); the optimal cut derived to maximize 90\%~CL sensitivity to each mass is indicated by a vertical dashed line.\label{fig:BDTScores}}
\end{figure}

The resulting GBDT distributions are shown in~\cref{fig:BDTScores} for the DPDM scenario: each panel shows the output signal/background classifications as a result of the \texttt{XGBoost} training for background (gray) vs.~signal (colored lines).
The three panels correspond to the light-mediator scenario $m_{\chi}/m_{A^\prime} = 5/15$~MeV (left, blue), a slightly heavier one at $10/30$~MeV (center, dark green), and a heavier-mass one $70/210$~MeV (right, orange).
In general, the signal/background discrimination behaves as expected; it is stronger for lighter mediator/dark-matter masses and then for heavier masses, separation becomes challenging.
While the results of~\cref{fig:BDTScores} are for the DPDM model scenario, we include a similar figure for the EPDM in Appendix~\ref{app:ElectrophilicDetails} (\cref{fig:BDTScores_Electrophilic}).

For a fixed combination of DM/mediator mass and $\alpha_D$, the expected signal rate is controlled directly by $y \equiv (\kappa/e)^2 \alpha_D (m_\chi/m_{A^\prime})^4$.
Fixing ourselves to a cut-and-count analysis, we can define $y_{90}$ as the value of $y$ for which we have 90\%~CL sensitivity to that set of parameters.
Doing so before any cut on the GBDT score amounts to determining $y$ such that we expect ${\sim}18.3$ signal events with $10^{21}$~POT collected by ICARUS from the NuMI beam.
We then determine, for each mass (using Asimov expectations and a Poisson log-likelihood), the optimal GBDT cut value that corresponds to the most sensitive $y_{90}$ post cut.
These cut values are indicated as vertical dashed lines in~\cref{fig:BDTScores,fig:BDTScores_Electrophilic} for each panel.

\begin{figure}
    \centering
    \includegraphics[width=0.85\linewidth]{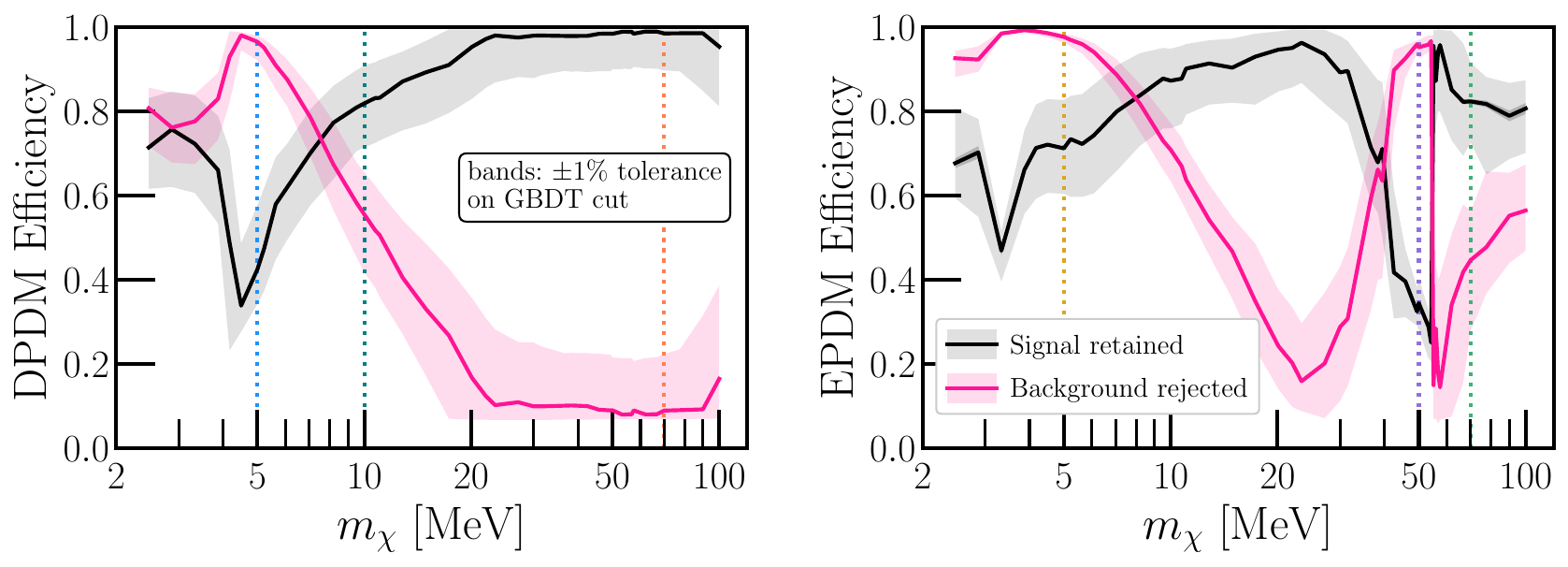}
    \caption{Signal retention (black) and background rejection (pink) efficiency as a function of $m_\chi$. The bands correspond to a $\pm 1\%$ impact on the resulting $y_{90}$ sensitivity.
    Vertical, dotted lines correspond to benchmark masses used throughout this work. \label{fig:SigBkgEfficiency}}
\end{figure}

Making this GBDT cut, we calculate for each mass, the fraction of signal retained above the cut and the fraction of background that is rejected -- we show this in~\cref{fig:SigBkgEfficiency} for the DPDM (left) and EPDM (right) scenarios.
In general, the goal is to have high signal retention and high background rejection.
When performing the cut on the GBDT score, we find that there is frequently a wide range of cut values that yield comparable $y_{90}$ sensitivity.
The shaded bands in~\cref{fig:SigBkgEfficiency} indicate the range of allowed efficiencies that lead to $y_{90}$ sensitivity within $\pm1\%$.
Finally, we note the various vertical, dotted lines in~\cref{fig:SigBkgEfficiency}, which correspond to the different benchmark parameters we have inspected throughout this section.

This figure shows many mass-dependent features which are relevant for this work, so we unpack them here for each panel for clarity.
\begin{itemize}
    \item \textbf{DPDM} (left panel): At high dark matter/mediator masses, the GBDT behaves relatively poorly and chooses to retain nearly all signal and reject nearly no background. This is because, at high mediator masses, the DM produced (predominantly from $\eta$ decay) scattering off electrons looks very similar to the neutrino/electron scattering distributions. For lower masses, DM will give lower-energy electron recoils which do not match the expectation from neutrino/electron scattering, allowing the GBDT to separate the two distributions, somewhat. Finally, around $m_\chi \approx 4.5$~MeV and $m_{A^\prime} \approx 14$~MeV, we see a peak in the background rejected/dip in the signal retained. At this mass, the resonantly produced DM (via $e^+ e^- \to A^\prime \to \chi \bar{\chi}$ in the target) starts to give electron recoils above the $75$~MeV threshold, providing a pileup of signal events at low recoil which can be separated from background. The relative fraction of DM scattering events expected from this annihilation process drops as $m_\chi$ approaches $10$~MeV, where the primary production mechanisms take over.
    \item \textbf{EPDM} (right panel): The electrophilic case is more nuanced, where electromagnetic interactions drive the signal production for all masses. At low masses, we see a similar feature where resonantly-produced dark matter starts to give events above threshold. As the mass increases, the  resonant energy rises to several GeV and their electron recoils move into region occupied by the background. The two recoil spectra are nearly identical and the background rejection is at its minimum around  20 MeV. Above $30$~MeV (or mediator masses around $90$~MeV), the resonant production will produce DM with $\mathcal{O}(10)$~GeV energy and subsequent electron recoils with several GeV kinetic energy -- substantially higher than those predicted by neutrino-electron scattering from the NuMI beam. This continues until masses around $50$~MeV -- at this mass, the energy necessary for a positron to produce $A^\prime$ resonantly is approximately $25$~GeV, and we do not expect many positrons at such high energies in the target from the NuMI beam. This causes the abrupt flip in the curves in the right panel as the resonance quickly leaves our sample. Finally at high masses, the highly boosted $A^\prime$ from resonant production, if there is any, are very unlikely to reach the off-axis detector. The bremsstrahlung channel and its  softer electron recoil spectrum with respect to background now dominate and drive the machine learning, leading to improvement in efficiency.
\end{itemize}

\begin{figure}[!htbp]
\centering
\includegraphics[width=\linewidth]{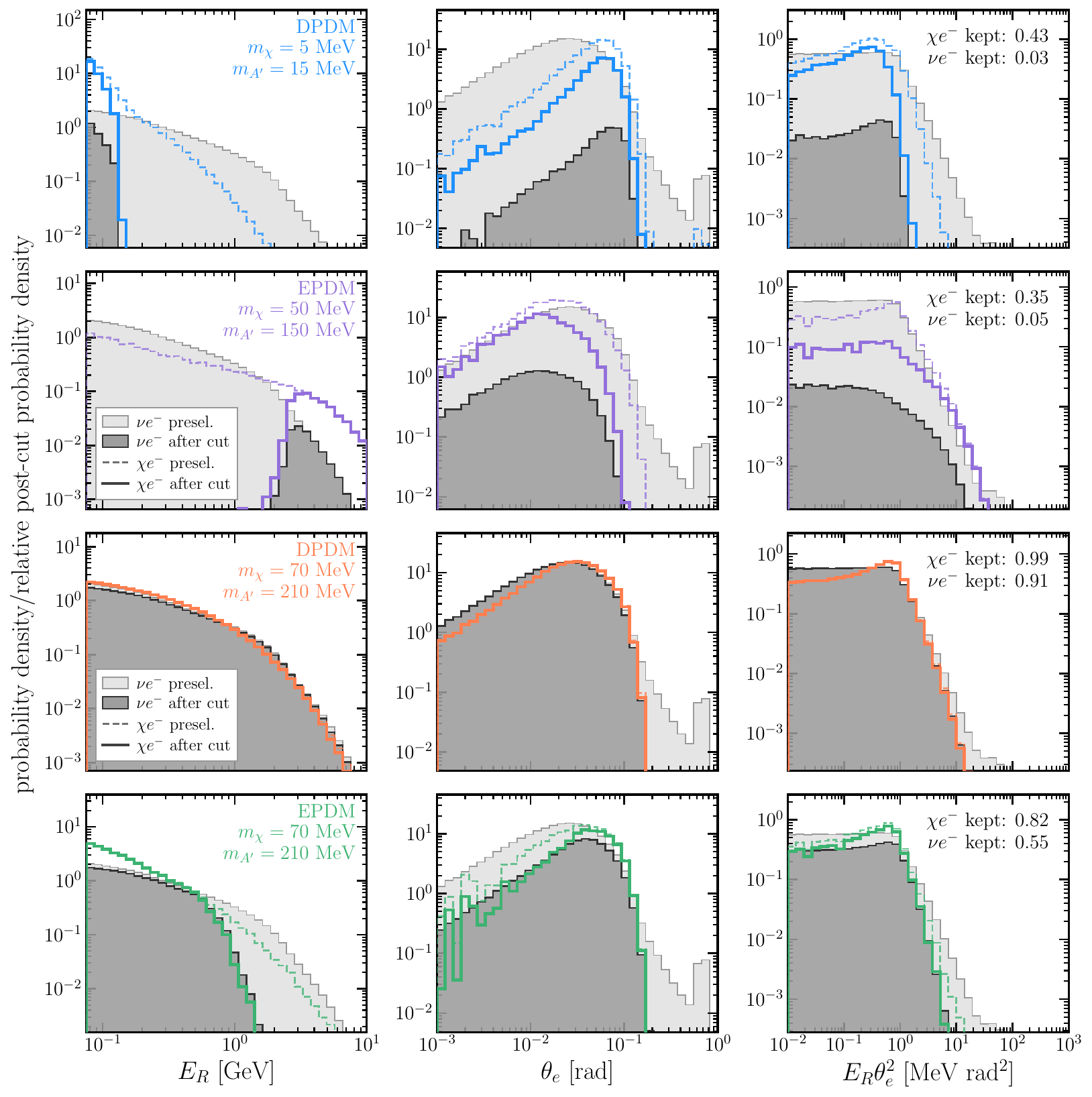}
\caption{Reconstructed event distributions before and after GBDT cuts for signal (colored lines) and neutrino/electron-scattering backgrounds (gray shaded histograms) for different mediator mass/mediator type scenarios. See text for further details.\label{fig:PostCutDistributions}}
\end{figure}

To emphasize these different points, we present a set of before- and after-cut distributions, of both signals and backgrounds, for four scenarios (different masses and/or mediator types) in~\cref{fig:PostCutDistributions}. Each row corresponds to a different mass/model (top row $15$~MeV dark photon, second row $150$~MeV electrophilic, third row $210$~MeV dark photon, bottom row $210$~MeV electrophilic), and the three columns correspond to the same kinematic variables reconstructed as shown in~\cref{fig:ReconstructedFeatures}.
In each case, the light gray histogram corresponds to the neutrino/electron scattering (after preselection of $E_R^{\rm reco.} \geq 75$~MeV), and the darker gray shows the distribution after applying the GBDT cut. The preselection distributions are area-normalized as probability densities, whereas the post-cut distributions are normalized so that they integrate to the fraction of events that survive the cut.
Similarly, the dashed colored lines (thick solid colored lines) correspond to signal distributions pre-(post-)GBDT cut.
Each mass/model has the fraction of signal events kept above the cut threshold as well as the fraction of neutrino/electron background events surviving that threshold listed in the right column.

In the top row of~\cref{fig:PostCutDistributions}, we see that the low-mass, dark-photon scenario prefers low-$E_R$ scattering (relative to the neutrino-scattering background). The GBDT picks up on this and cuts, eliminating $97\%$ of the background while retaining $43\%$ of the signal. (This behavior is similar in the electrophilic-mediator case at this low mass.)
For medium-mass electrophilic mediators ($150$~MeV, second row), the resonant annihilation yields a distribution that has significant support at large $E_R$. The GBDT effectively cuts on $E_R \gtrsim 2.5$~GeV, keeping approximately a third of the signal while rejecting $95\%$ of the neutrino background.
The third row focuses on a relatively heavy dark-photon scenario ($210$~MeV). Here, the signal's recoil-energy spectrum is nearly identical to the neutrino-scattering background, and so the GBDT cannot do much -- almost $10\%$ of background is eliminated while retaining practically all of the signal.
Finally, for a heavy electrophilic mediator (also $210$~MeV, bottom row), the electromagnetically-produced signal gives a significant contribution to the low-$E_R$ portion of the spectrum. As a result, the GBDT can cut away nearly half of the background while retaining over $80\%$ of the signal.

We highlight here that, depending on which mediator scenario/what particle masses are involved, the GBDT can leverage the signal/background kinematics in nontrivial ways. For instance, in the second row (EPDM, $50/150$~MeV), the left panel (recoil-energy distribution) indicates that the GBDT cut is effectively keeping only events with $E_R \gtrsim 2.5$~GeV. However, in the top row (DPDM, $5/15$~MeV), the left panel shows that the cut is \textit{more powerful} than only a cut on $E_R \lesssim 150$~MeV -- there is significant background reduction due to the correlation between recoil energies and the direction of the outgoing electrons in ICARUS.

\subsection{Sensitivity and Existing Constraints}
With the above machinery, we may calculate the expected ICARUS sensitivity given a fixed exposure as a function of different model parameters.
Before comparing our ICARUS sensitivity results against existing constraints, we first compare what can be attained using the GBDT methods discussed in this work against (a) what can be accomplished if only the typical $E_R \theta_e^2$ cut is used (to eliminate charged-current quasielastic backgrounds, but all neutrino/electron elastic scattering remains) or (b) what could be achieved in a (hypothetical, unrealistic in the case of ICARUS in the NuMI beam) zero-background search.
\begin{figure}[!t]
\centering
\includegraphics[width=0.85\linewidth]{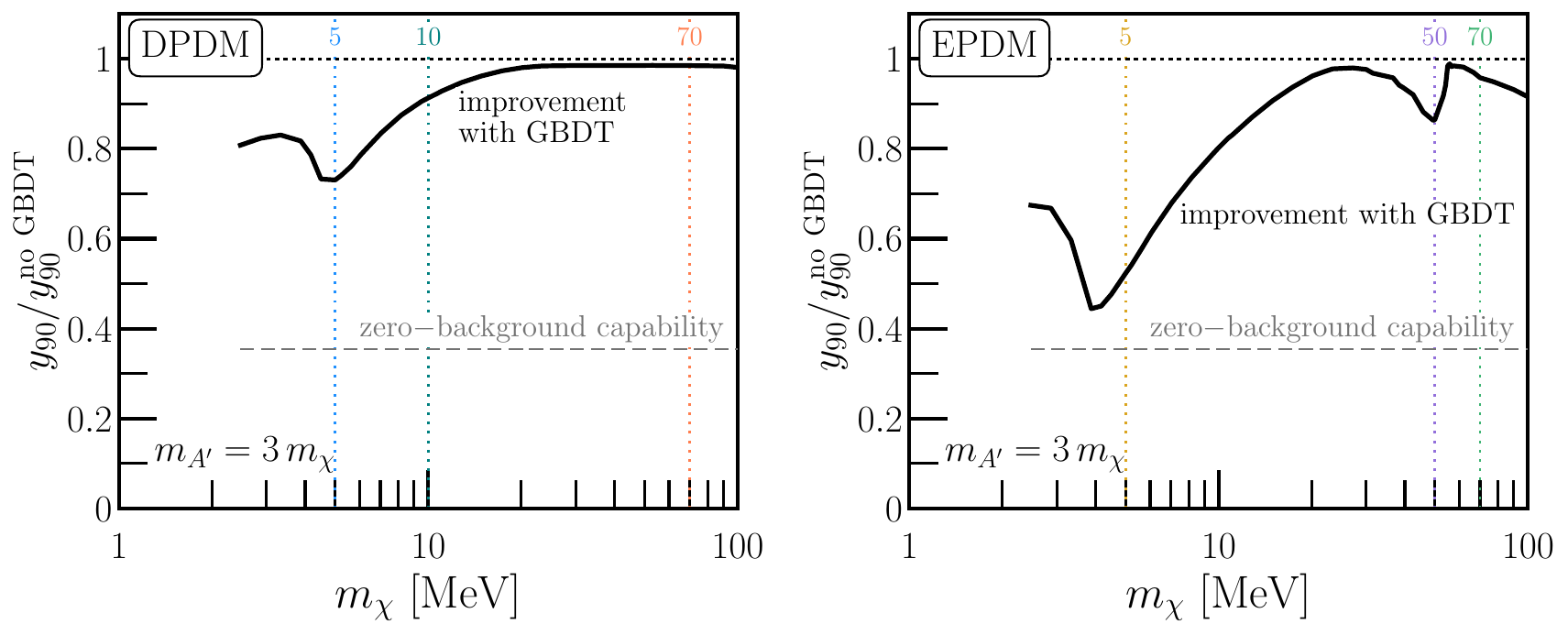}
\caption{The ratio of 90\% CL sensitivity to the signal-scaling parameter $y$, comparing our sensitivity with applying a GBDT cut to performing a counting analysis prior to any GBDT implementation. The thin, dashed line shows the improvement one could achieve if an unrealistic, zero-background search were possible.
Vertical, colored, dotted lines with labels correspond to different benchmark masses in each model scenario.\label{fig:Sensitivity_BackgroundComparison}}
\end{figure}
This comparison is shown in~\cref{fig:Sensitivity_BackgroundComparison} for the dark-photon (left) and electrophilic (right) mediator cases, with $m_{A^\prime} = 3m_{\chi}$ fixed.
We present the sensitivity as a ratio relative to the expected sensitivity without the GBDT, so this result is independent of our choice of $\alpha_D$.
We see that the zero-background capability corresponds to a factor of ${\sim}4$ stronger sensitivity in $y$ -- signal event rates scale with $y^2$ (for any fixed $\alpha_D$), so a factor of ${\sim}13.5$ higher signal rate is necessary given the expected ${\sim}112$ background events.

With the GBDT, however, we can improve sensitivity dramatically, depending on the mediator/DM mass.
The best improvement arises at relatively low mediator masses, near the range where resonant production yields a significant low-recoil-energy signature that the GBDT can exploit well.
In the electrophilic case, this improvement is dramatic enough to reduce $y_{90}$ by a factor of more than $2$, corresponding to sensitivity to signal rates a factor of $5$ lower than what can be achieved without the GBDT.

Equipped with our updated background projections (relative to background-free analyses, e.g.~\cite{Buonocore:2019esg}), additional production mechanisms via electromagnetic showers, and the capability of the GBDT, we can now compare our sensitivity against existing constraints.
\vspace{0.5em}

\noindent\textbf{\textit{Existing constraints --}} We are interested in comparing our sensitivity against existing constraints; here we briefly summarize the most stringent constraints in the mediator-mass range of interest that apply to each of the dark-photon and electrophilic-gauge-boson mediator models. For clarity, we do not show every constraint in the resulting sensitivity figure and instead highlight those that contribute to the strongest constraint for at least some portion of parameter space.

For both DPDM and EPDM, the NA64 experiment~\cite{NA64:2023wbi,NA64:2023ehh,NA64:2025ddk} provides the strongest constraint for a wide range of $m_\chi$.
The experiment searches for missing energy/momentum in the $e^\pm Z \to e^\pm Z A^\prime$ emission.
Additionally, running in positron-beam mode, they search for missing energy via $e^+ e^- \to (\gamma) A^\prime$, matching the resonant energy of the impinging positrons.

BaBar  \cite{BaBar:2017tiz} is sensitive to $A^\prime$ production through $e^+ e^- \to \gamma A^\prime$ collisions, and constrains $y \lesssim 10^{-9}$ for both the electrophilic and dark-photon mediator scenarios -- this dominates the constraints at higher mediator masses.

COHERENT \cite{COHERENT:2021pvd} can search for $\chi$ scattering where the DM is produced in the spallation source via the protons on target, and then the DM travels to the CsI detector and scatters off the nuclei therein.
In the DPDM scenario, this leads to the strongest constraints around $m_\chi \approx 30$~MeV.

Additional unshown constraints include E137~\cite{Bjorken:1988as,Batell:2014mga} (electron beam-dump production followed by DM/electron scattering similar to our analysis), MiniBooNE-DM~\cite{MiniBooNE:2017nqe,MiniBooNEDM:2018cxm} (similar to the setup in COHERENT), and a variety of neutrino scattering/oscillation results in the electrophilic case~\cite{Coloma:2020gfv,Bilmis:2015lja,TEXONO:2009knm,Borexino:2017rsf} (modifications of oscillations due to novel matter effects or nonstandard neutrino/electron scattering due to the light mediator).
\begin{figure}[!t]
    \centering
    \includegraphics[width=0.85\linewidth]{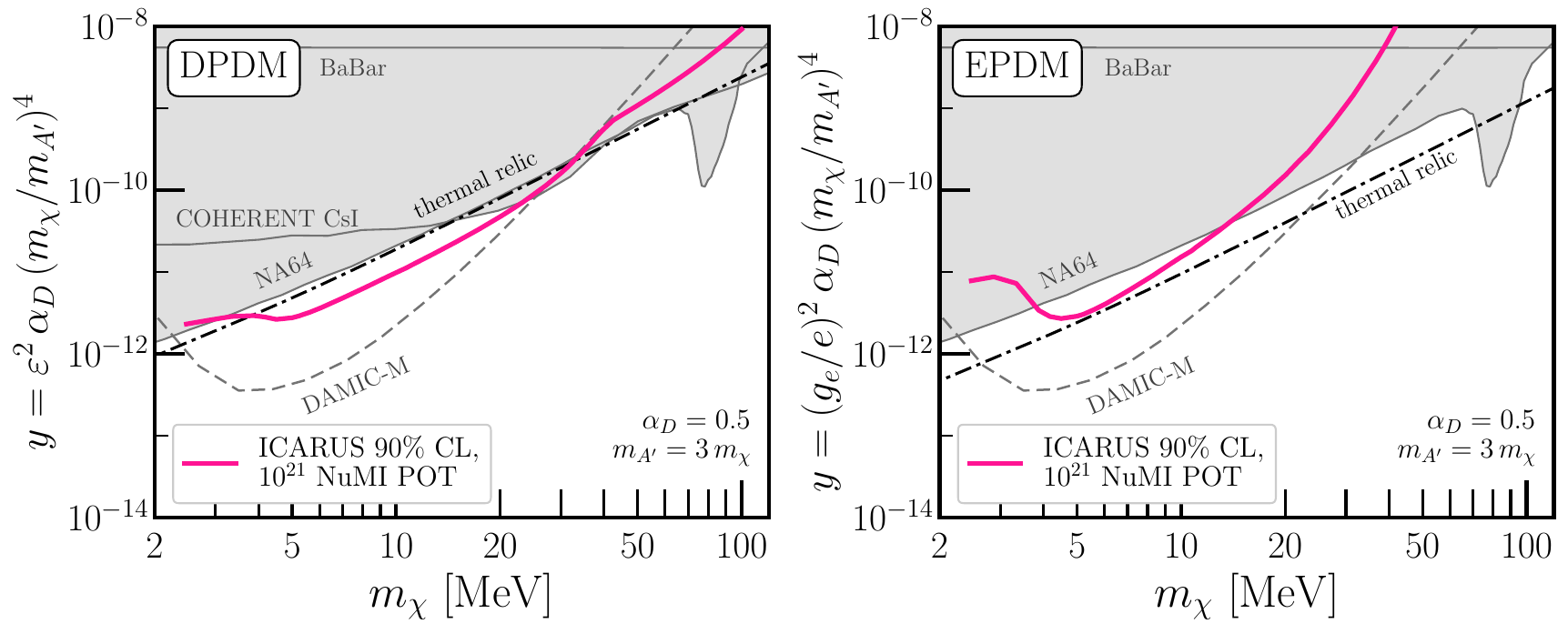}
    \caption{Sensitivity (pink) at 90\%~CL to dark matter scattering in ICARUS, assuming $10^{21}$~POT exposure from the NuMI beam. The left (right) panel shows the scenario for dark-photon (electrophilic) dark matter. Existing constraints are shown as shaded regions and discussed in the text; the DAMIC-M constraint, assuming the DM comprises 100\% of the local relic density, is shown as a dashed line. The parameter combination for which the thermal relic abundance matches the observed density today is shown as a dot-dashed line.\label{fig:Sensitivity_ExistingConstraints}}
\end{figure}

Finally, if the $\chi$ state is truly the dark matter with a relic abundance matching the observed overall DM abundance today, then it can be searched for in direct-detection experiments. At these lower masses, dark matter/electron scattering is the best channel for such a search, and the DAMIC-M experiment has world-leading constraints in this regime~\cite{DAMIC-M:2023gxo,DAMIC-M:2025luv}. In~\cref{fig:Sensitivity_ExistingConstraints}, we present DAMIC-M's constraint as a dashed line, since it applies only if the relic abundance of $\chi$ is sufficiently high.
\vspace{0.5em}

\noindent\textbf{\textit{ICARUS Sensitivity --}} In~\cref{fig:Sensitivity_ExistingConstraints}, we show the ICARUS-NuMI 90\%~CL sensitivity as a function of $m_\chi$, assuming $m_{A^\prime} = 3m_{\chi}$ and $\alpha_D = 0.5$.
This is a statistical-uncertainty-only sensitivity, corresponding to $\Delta\chi^2 = 2.71$ and $10^{21}$ protons on target.
We note that, after taking advantage of the GBDT, we perform only a counting analysis of signal-vs.-background, and so it is possible that further optimization will bring this sensitivity down slightly further.
Since~\cref{fig:Sensitivity_ExistingConstraints} assumes $\alpha_D = 0.5$, the ICARUS sensitivity stands out relative to other types of searches, such as NA64~\cite{NA64:2023wbi,NA64:2023ehh,NA64:2025ddk} which searches for invisible $A^\prime$ emission and is therefore sensitive to $\kappa^2$ (independent of $\alpha_D$). 
We find that if we allow for smaller $\alpha_D$, the ICARUS sensitivity becomes comparable to the NA64 constraint when $\alpha_D \approx 0.1$ -- this scenario is shown in Appendix~\ref{app:alternativesensitivity} in~\cref{fig:Sensitivity_ExistingConstraints_loweralpha}.
While the DAMIC-M constraints~\cite{DAMIC-M:2023gxo,DAMIC-M:2025luv} are more stringent than our sensitivity for much of the relevant parameter space, we note that these can be avoided if $\chi$ comprises only a fraction of the relic density of dark matter present in the universe today (without altering the parameter space to which ICARUS is sensitive).

\section{Discussion \& Conclusions}\label{sec:Conclusions}
Searches for beyond-the-standard-model physics at neutrino facilities -- especially those situated near high-intensity, accelerator-proton sources -- are becoming very powerful.
At the same time, the beam intensity that benefits such searches also leads to seemingly irreducible neutrino-scattering backgrounds, including neutrino/electron scattering as a background for dark-matter/electron scattering signals.
Even in a detector situated off-axis from a beam, such as the ICARUS detector and the NuMI beam, $\mathcal{O}(100)$ such background events can be expected during a reasonable data accumulation window.

In this work, we demonstrate how such backgrounds impact the sensitivity to the search for light dark matter produced in the NuMI beam.
We build off previous work and consider two model scenarios, one in which the dark matter scatters with the detector's electrons via exchange of a dark photon which couples to the Standard Model particles proportional to their electric charge.
As a second, newly considered model, we also explore the case where the mediator is an electrophilic gauge boson; here, production is driven nearly completely by the electromagnetic showers (electrons, positrons, and photons) propagating through the NuMI target.

In facing these backgrounds, we leverage the unique geometry of the off-axis detector to separate signal from background, even if the signature (a single, high-energy electron) is the same in both cases.
Neutrinos are produced with a given expected spectrum, yielding electrons with a certain predicted recoil-energy distribution.
Additionally, neutrinos tend to be produced in the NuMI decay volume, arriving at the ICARUS detector in a (slightly) different direction than dark matter produced predominantly in the NuMI target.
Leveraging the different energy distributions and recoil-electron directions, we deploy a gradient-boosted decision tree to optimize this separation.
We find that using such a strategy can, especially for DM masses less than approximately $20$~MeV, bring our sensitivity from a background-dominated situation to a nearly-zero background one.

Overall, ICARUS offers very strong sensitivity to such light dark matter scenarios, and using its reconstruction capabilities to the fullest will allow for competitive searches with other approaches, like searches for indirect production in electron beam-dump or electron/positron collider facilities, as well as searches for dark matter scattering with electrons in direct-detection experiments.
Continuing to develop such complementary searches for new phenomena will maximize our odds of discovery with the current neutrino facilities and in the decades to come as further experiments are constructed.

\section*{Acknowledgements}
We thank Austin Schneider for providing \texttt{g4numi} samples and for helpful discussions regarding this work. LFTA is grateful to the Fermilab Theory Division for its warm hospitality and to Lucas Magno for his valuable insights. KJK and KN are supported in part by the U.S. Department of Energy under grant No.~DE-SC0010813.
LFTA received full financial support from the São Paulo Research Foundation (FAPESP) through the following contracts 2024/03749-7 and 2025/07427-7.
 RZF is partially supported by FAPESP  and by  Conselho Nacional de Desenvolvimento Científico e Tecnológico (CNPq).
This manuscript is based upon work
supported by Fermi Forward Discovery Group, LLC under Contract No. 89243024CSC000002 with the U.S.
Department of Energy, Office of Science, Office of High Energy Physics.
The work of P.M. is partially supported by the U.S. Department of Energy, Office of
Science, Office of Advanced Scientific Computing Research, Scientific Discovery through Advanced Computing (SciDAC-5) program, grant ``NeuCol'', DE-AC02-07CH11359. 
During this work, we used Claude (Anthropic) to assist with writing code and generating figures. All code and visualizations were reviewed and verified and we take full responsibility for the results.

\appendix
\section{Neutrino Flux Details at ICARUS from NuMI}\label{app:neutrino_fluxes}
In the main text, we show comparisons of the expected neutrino flux and neutrino/electron-scattering event rates in ICARUS stemming from the NuMI beam; in this appendix, we provide further details.
\begin{figure}
    \centering
    \includegraphics[width=\linewidth]{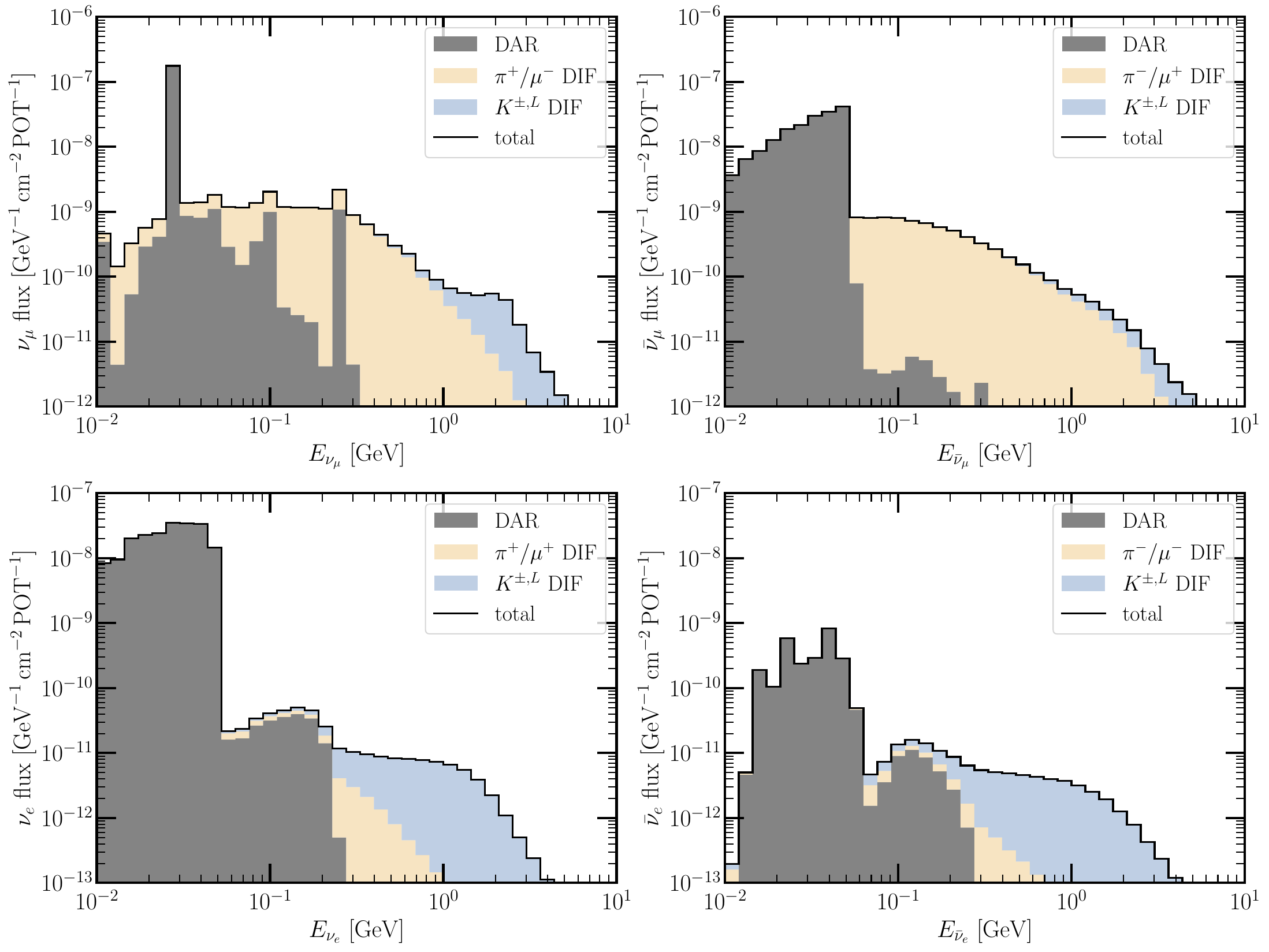}
    \caption{Neutrino fluxes of different flavors at ICARUS due to the NuMI beam, operating in forward-horn-current (i.e.~neutrino) mode, broken down by the contribution types. In each panel, gray indicates neutrinos coming from meson/lepton decay-at-rest, beige indicates those from pion or muon decay in flight, and light blue from charged kaons and $K_L^0$ mesons.\label{fig:NuMIFluxes_Neutrinos_Detailed}}
\end{figure}
Specifically,~\cref{fig:NuMIFluxes_Neutrinos_Detailed} demonstrates a detailed breakdown of our neutrino flux simulation at ICARUS due to the NuMI beam when operating in neutrino mode (forward horn current).

Different flavor contributions will have different relative relevance for neutrino/electron scattering backgrounds due to the flavor-dependent cross sections.
Additionally, much of the decay-at-rest contributions (dark gray portions) will not contribute to a realistic search due to the low-energy electrons they will tend to produce.
Nevertheless, we include these contributions for completeness.

\section{Detector Geometry and Ray-box Weighting}
\label{app:raybox}
In this appendix we describe how the dark-matter and neutrino samples of~\cref{subsec:Production} are propagated to ICARUS and converted into expected electron-scattering events, and we comment on a subtlety in the normalization of these events that is relevant for an off-axis detector.

\paragraph{Geometry.}
We model the ICARUS active volume as a single rectangular box with transverse dimensions $5.34~\mathrm{m}\times2.86~\mathrm{m}$ and depth $D = 20~\mathrm{m}$ along the beam direction. Its front face is located $795~\mathrm{m}$ downstream of the NuMI target, and its center is $\theta_{\rm OA}\simeq 101~\mathrm{mrad}$ off the beam axis. Every simulated particle $i$ (a $\chi$ from meson decay or from the electromagnetic shower, or a neutrino) is described by its production point $\vec r_i$, its four-momentum $p^\mu_i$ and a weight $w_i$, the expected number of such particles per POT.

\paragraph{Azimuthal resampling.}
The off-axis detector only occupies a small azimuthal slice of the flux. To increase the Monte Carlo statistics we exploit the approximate azimuthal symmetry of production about the beam axis: each particle is rotated about the beam axis by $N_\phi$ random angles $\phi_k$, and each rotated copy carries weight $w_i/N_\phi$. 

For every rotated trajectory we compute the entry and exit distances $s^{\rm in}_{ik}$ and $s^{\rm out}_{ik}$ with the box using a standard slab (ray/axis-aligned-box) intersection, which defines the chord length
\begin{equation}
  \ell_{ik} = s^{\rm out}_{ik} - s^{\rm in}_{ik} \qquad (\ell_{ik}=0 \text{ if the ray misses the box}).
\end{equation}

We note that at $\theta_{\rm OA}\simeq 101~\mathrm{mrad}$, a particle may enter or leave the detector through any of its faces and drift $\mathcal{O}(1\,\mathrm{m})$ transversely while traversing the $20~\mathrm{m}$ depth, comparable to the transverse size of the detector.

\paragraph{Event weights.}
For a particle crossing a length $\ell$ of argon with electron density $n_e = N_e/V$ (with $V$ the box volume and $N_e$ the number of electrons in the active mass), the probability to scatter is $n_e\,\sigma\,\ell \ll 1$. The expected number of events is therefore
\begin{equation}
  N = N_{\rm POT}\sum_i \frac{w_i}{N_\phi}\sum_{k=1}^{N_\phi} n_e\,\sigma_i\,\ell_{ik},
  \label{eq:raybox_N}
\end{equation}
where $\sigma_i$ is the cross section of Eq.~\eqref{eq:sigmaDM} (or Eq.~\eqref{eq:sigmaNu} for neutrinos) integrated over the simulated recoil-energy range. For each intersecting trajectory, we generate electron recoil distributed according to $d\sigma_i/dE_R$, with the scattering angle following from Eq.~\eqref{eq:costheta}, and the interaction vertex is drawn uniformly along the chord $[s^{\rm in}_{ik}, s^{\rm out}_{ik}]$ (smeared by $1~\mathrm{cm}$).

\section{Kinematic Distributions \& GBDT Features for Electrophilic Gauge Boson Scenario}\label{app:ElectrophilicDetails}
Throughout our discussion of signal/background separation in the main text, and in the results of~\cref{fig:ReconstructedFeatures} and~\cref{fig:BDTScores}, we focused on the DPDM scenario. Here, we repeat this process for the EPDM and offer some remarks on the differences between the two situations.
\begin{figure}[!t]
    \centering
    \includegraphics[width=\linewidth]{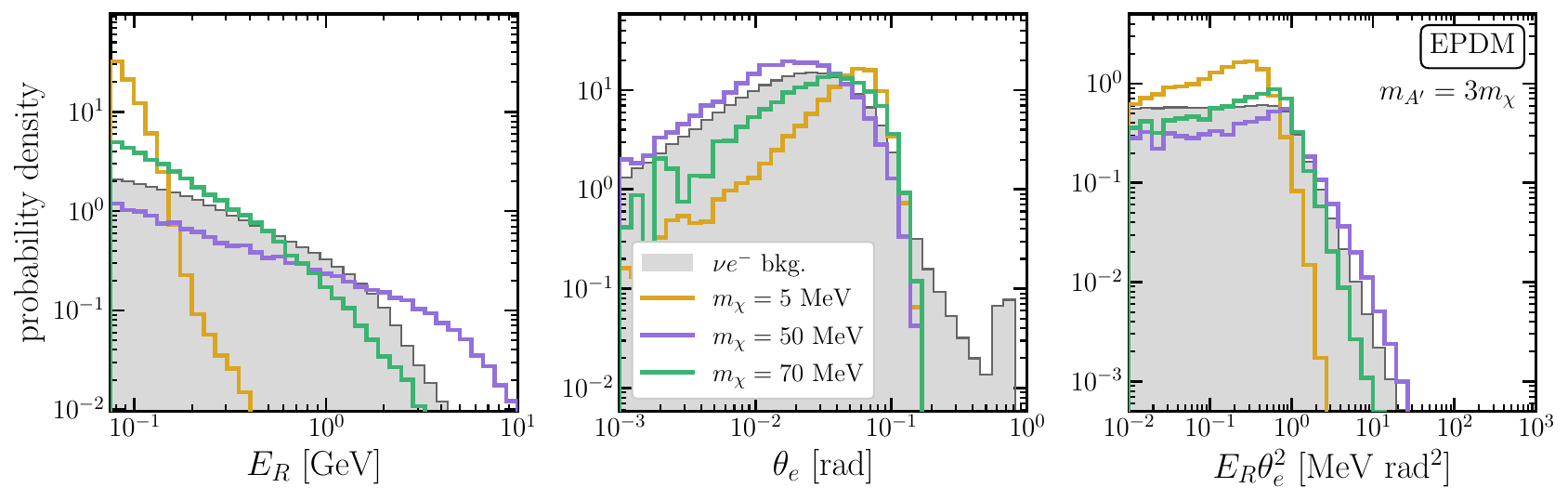}
    \caption{Akin to~\cref{fig:ReconstructedFeatures}, the probability distributions of reconstructed electrons from background (gray) and EPDM signal (colored lines).\label{fig:ReconstructedFeatures_Electrophilic}}
\end{figure}
We start with the kinematic distributions in~\cref{fig:ReconstructedFeatures_Electrophilic}. 
There are many similarities, as we change mediator mass, with the DPDM scenario. Overall, the differences between signal and background are more pronounced due to the low-energy nature of DM produced via electromagnetic showers (favored over the ``primary'' production mechanisms that dominate in the dark photon scenario). From this, we generically expect greater signal-to-background separation in the EPDM scenario.

\begin{figure}[!b]
\centering
\includegraphics[width=\linewidth]{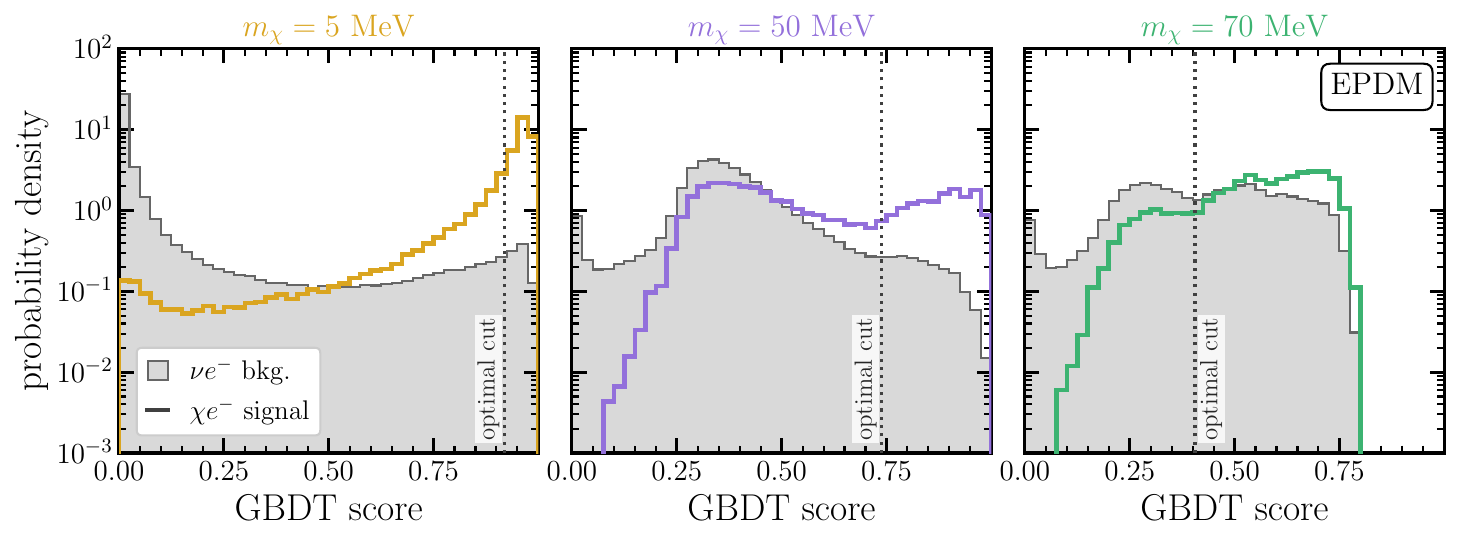}
\caption{Akin to~\cref{fig:BDTScores}, the GBDT distribution of signal (colored lines) vs.~neutrino-scattering backgrounds (gray histograms), for the EPDM scenario.\label{fig:BDTScores_Electrophilic}}
\end{figure}
In~\cref{fig:BDTScores_Electrophilic}, we repeat the analysis of~\cref{fig:BDTScores} but for the EPDM scenario and a slightly different choice of DM/mediator masses.
We show the combination of $5/15$~MeV (left, gold), $50/150$~MeV (middle, purple), and $70/210$~MeV (right, green) which demonstrate a wide array of physics reasons for the separability of signal vs.~background by use of the GBDT.
For example, at $50/150$~MeV (middle), electromagnetic DM production that dominates allows for signal/background separation in a way that is not possible for the same mass for DPDM.
Features present here are reflected in the background-rejection/signal-efficiency of the right panel in~\cref{fig:SigBkgEfficiency}.

\section{Additional Sensitivity Projections and Discussion}\label{app:alternativesensitivity}
\begin{figure}[!t]
    \centering
    \includegraphics[width=0.85\linewidth]{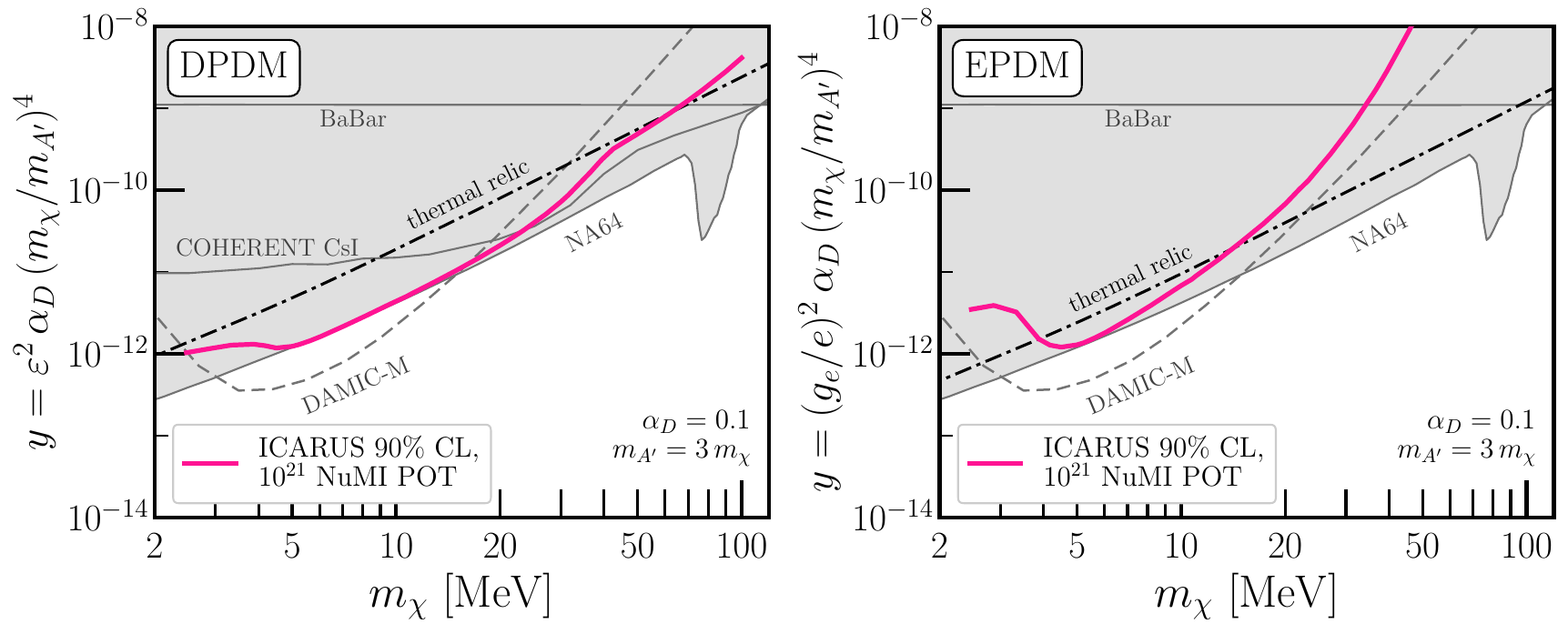}
    \caption{ICARUS 90\%~CL sensitivity with $10^{21}$~POT from NuMI, now assuming $\alpha_D = 0.1$ (in contrast with $\alpha_D =0.5$ in~\cref{fig:Sensitivity_ExistingConstraints}).\label{fig:Sensitivity_ExistingConstraints_loweralpha}}
\end{figure}

In the main text, we showed ICARUS sensitivity to DPDM and EPDM assuming $\alpha_D = 0.5$, a relatively large benchmark point. The different constraints have different dependence on $y$ and therefore $\alpha_D$ so, for comparison, we show the sensitivity compared against existing constraints for $\alpha_D = 0.1$ in~\cref{fig:Sensitivity_ExistingConstraints_loweralpha}.
Generally, for $\alpha_D \lesssim 0.1$, ICARUS will not be able to attain world-leading sensitivity for either DPDM or EPDM across the mass range of interest.

Returning to the $\alpha_D = 0.5$ scenario and the DPDM model, we are also interested in which production mechanism drives the sensitivity of our result across different mediator/DM masses.
\begin{figure}[!b]
    \centering
    \includegraphics[width=0.45\linewidth]{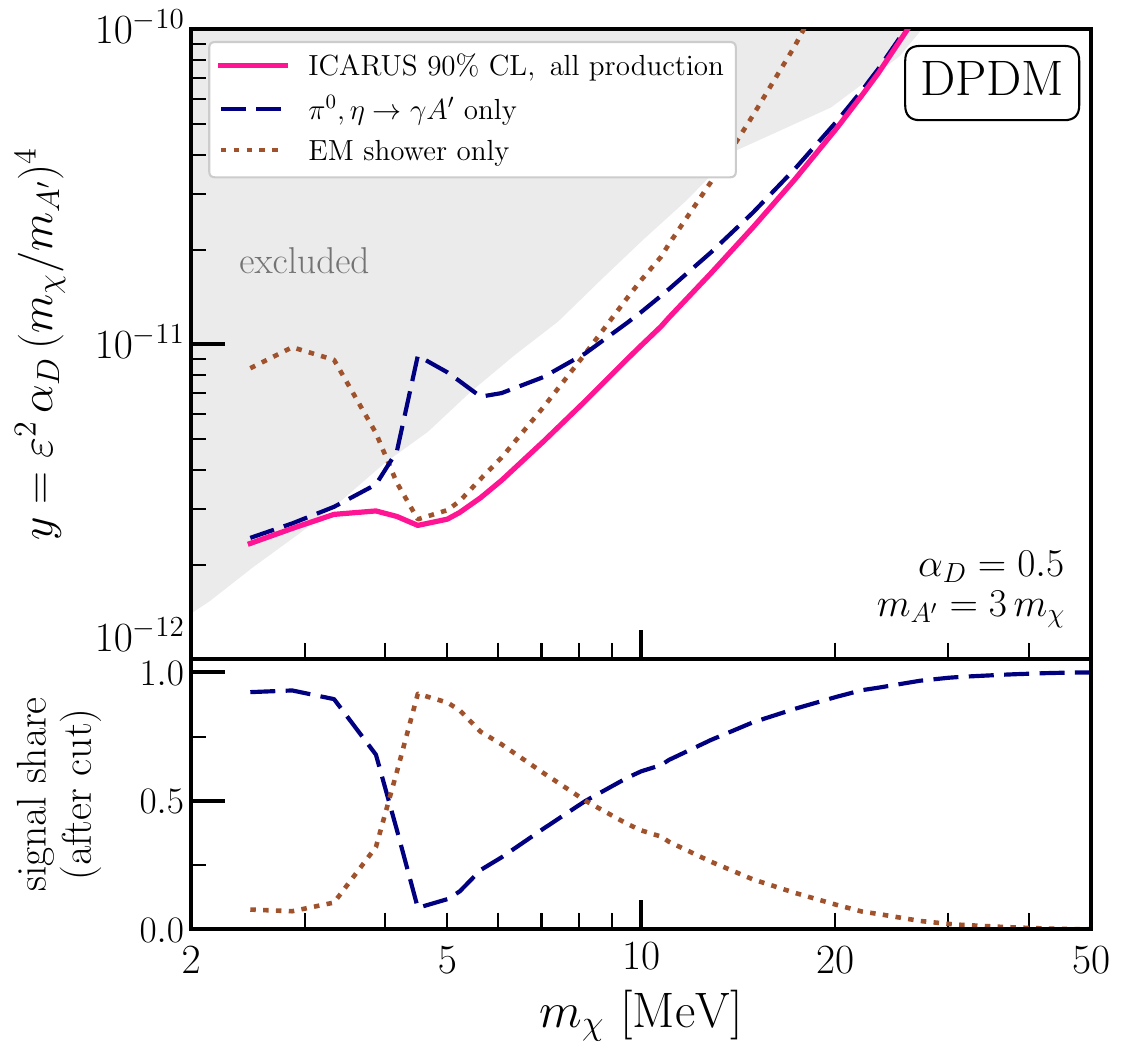}
    \caption{Top: Sensitivity of ICARUS (pink) across dark matter mass for the DPDM scenario compared against existing constraints (gray). In the blue and gold dashed lines, we demonstrate what sensitivity would be accomplished if only neutral-meson or electromagnetic production was included in the signal predictions (noting that the GBDT has \textit{not} been retrained to consider this hypothetical). 
    Bottom: The share of post-cut signal rate from each of the two production classes.\label{fig:Sensitivity_SourceBreakdown}}
\end{figure}
Without retraining our GBDT, we ask what degree of sensitivity can be attained if we consider \textit{only} meson-decay production or electromagnetic shower production across the mass range.
The resulting sensitivity breakdown is shown in the top panel of~\cref{fig:Sensitivity_SourceBreakdown} for the meson-decay (blue) and the EM production (gold) against our nominal sensitivity (pink).
If we hypothetically trained the GBDT assuming only one signal class is present in the sample, then these individual lines would likely improve -- however, our point in showing~\cref{fig:Sensitivity_SourceBreakdown} is to indicate that the electromagnetic production of DPDM, which has not previously been considered in such analyses, is necessary to reach the maximum possible sensitivity of ICARUS (and other searches for light dark matter in neutrino-beam facilities).
The bottom panel of~\cref{fig:Sensitivity_SourceBreakdown} demonstrates this further, showing the post-cut share of the signal in each of the two classes of production.

\bibliographystyle{apsrev4-1}
\bibliography{refs}

\end{document}